\documentclass[letterpaper,12pt]{article}
\usepackage[utf8]{inputenc}
\usepackage{lipsum}
\usepackage[margin=0.7in]{geometry}
\usepackage{mathptmx}
\usepackage{xfrac}
\usepackage{graphicx}
\usepackage{float}
\usepackage{subcaption} 
\usepackage{wrapfig}
\usepackage{amsmath}
\usepackage{amssymb}
\usepackage{epstopdf}
\usepackage{setspace}
\usepackage{mathtools, nccmath}
\usepackage{fancyhdr}
\allowdisplaybreaks
\usepackage[
    style=numeric-comp,
    bibstyle=phys,
   articletitle=true,
    biblabel=brackets,
    backend=biber,eprint=true,sorting=none
]{biblatex}
\usepackage{hyperref}
\hypersetup{
  colorlinks = true,
            allcolors  = red,
            citecolor  = blue}
\usepackage[compact]{titlesec}
    \titlespacing{\section}{0pt}{1ex}{1ex}
    \titlespacing{\subsection}{0pt}{1ex}{0ex}
    \titlespacing{\subsubsection}{0pt}{0.5ex}{0ex}

\DeclareUnicodeCharacter{0327}{,}
    
\def\bea{\begin{eqnarray}}
\def\eea{\end{eqnarray}}
\def\be{\begin{equation}}
\def\ee{\end{equation}}

\title{Effect of anisotropy on the evolution of Yang-Mills fields in expanding spacetime}
\author{Narasimha Reddy Gosala \footnote{narasimha.gosala@uleth.ca}\\ 4401 University Drive, University of Lethbridge, Lethbridge, Canada}
\date{\vspace{-5ex}}

\begin{document}

\maketitle

\begin{abstract}
Weakly anisotropic expansion can generate anisotropic stress in an initially isotropic Yang--Mills condensate while leaving its radiation-like dilution nearly unchanged. We study this response for a homogeneous classical \(SU(2)\) field on prescribed FLRW and Bianchi I backgrounds. In spatially flat FLRW spacetime, a single exact solution in conformal time describes the isotropic condensate during the de Sitter, radiation-dominated, and matter-dominated eras. Its energy density scales as \(a^{-4}\), allowing bounds on extra radiation from Big Bang nucleosynthesis to constrain the initial energy density of a decoupled condensate. In Bianchi I spacetime, the same initially isotropic field configuration retains equal pressures under shear-free expansion but develops unequal pressures when the directional expansion rates differ. In our radiation-era example, the largest difference between two pressures reaches \(4.4\%\) of the condensate energy density, while the fractional change in \(\rho_{\rm ym}\bar a^4\), with \(\bar a\) the mean scale factor, remains below \(1.1\times10^{-5}\) over the same interval.
\end{abstract}

%-------------------------------------------------
\section{Introduction}

Yang--Mills (YM) fields describe the non-Abelian gauge interactions of the Standard Model (SM). A familiar example is quantum chromodynamics (QCD), in which gluons carry colour charge and interact both with quarks and among themselves. Above the QCD confinement scale, these interactions govern the thermodynamics and transport properties of the quark--gluon plasma \cite{QGP,QGPbook}. Non-Abelian gauge fields have also been studied in models of inflation \cite{gaugeflation,gaugeflation1} and in other cosmological models \cite{DE,DE1}.  They are also be investigated as belonging to a hidden sector \cite{hidden,hidden1,hiddenstring}. If the sector is decoupled from the visible plasma and remains unconfined through nucleosynthesis, the field can contribute to the radiation density during that epoch.

A spatially homogeneous condensate provides a simple setting in which to study the evolution of a classical YM field. Even in the absence of spatial gradients, the gauge-field components interact through the non-Abelian terms in the field equations. In earlier work, we studied fluctuations around an isotropic \(SU(2)\) condensate and their interaction with a gravitational wave \cite{gnr}. We also examined the interaction of YM waves with gravitational waves \cite{gnr1}. Here, we return to the homogeneous condensate itself and ask how its energy density and pressures evolve as the universe expands.

Homogeneous YM fields have been studied in a range of cosmological backgrounds \cite{DE,DE1,Dyadichev,Galtsov,Galtsov1991}. A useful starting point is an isotropic condensate in spatially flat Friedmann--Lemaitre--Robertson--Walker (FLRW) spacetime. Its three directional pressures are equal, and the field obeys the radiation equation of state $P_{\rm ym}=\rho_{\rm ym}/3$ \cite{Galtsov1991}. When isotropy is relaxed, tracelessness of the classical YM stress tensor still requires $P_x+P_y+P_z=\rho_{\rm ym}$, fixing the mean pressure at $\rho_{\rm ym}/3$. Each directional pressure, however, enters the energy conservation equation with its own directional expansion rate. We are interested in asking that how closely can the energy density follow radiation-like dilution when the three pressures evolve differently?

Bianchi I spacetime allows us to address this question while retaining spatial homogeneity and flatness \cite{Bianchi}. Barrow, Jin, and Maeda studied the coupled evolution of YM fields, perfect fluids, and the Bianchi I geometry during radiation and matter domination \cite{barrow}. Here, we prescribe the directional scale factors and neglect the backreaction of the YM field on the geometry. We can therefore evolve the same initially isotropic condensate on backgrounds with equal and unequal directional expansion rates. This comparison isolates the pressure difference generated by the expansion.

We consider the de Sitter, radiation-dominated, and matter-dominated eras. In FLRW spacetime, we obtain the exact condensate solution in conformal time and express it in cosmic time for each era. For a decoupled condensate that remains unconfined and radiation-like through Big Bang nucleosynthesis (BBN), the conservation of \(a^4\rho_{\rm ym}\) also allows us to constrain its initial energy density. We use the BBN limit on extra radiation \cite{Yeh2022} to bound the condensate density at a reference temperature and translate that bound to the epoch at which the field initial data are specified.

For the Bianchi I analysis, we adopt two choices of directional scale factors following Ref. \cite{Bianchiscale}. In Case I, the scale factors are proportional, so all three directions expand at the same rate. On this shear-free background, we examine how unequal initial field strengths redistribute the directional pressures as the condensate evolves. An initially isotropic condensate on the same background remains isotropic and provides an exact reference solution. In Case II, constant additive offsets between the scale factors give unequal directional expansion rates. We match the initial field strengths in a comoving orthonormal frame to those of the isotropic Case I reference and follow the subsequent evolution of the directional pressures and the total energy density.

Section \ref{sec:YMFLRW} presents the FLRW solutions and the BBN bound on the energy density of a decoupled YM condensate. Section \ref{sec:YMBianchi} examines the two Bianchi I backgrounds and discusses the cosmological implications of the resulting homogeneous anisotropic stress. Section \ref{sec:conclusion} summarizes our findings.

%--------------------------------------------------
\section{Yang-Mills fields in FLRW spacetime}{\label{sec:YMFLRW}}
We start with $SU(N)$ Yang-Mills (YM) theory in curved spacetime with the action as \cite{Peskin}
\begin{equation}
    S = - \frac{1}{4}\int d^4x \sqrt{-g}\ F^{a\mu\nu} F^a_{\mu\nu},
\end{equation}
with $g$ as determinant of metric tensor $g_{\mu\nu}$ and $F^a_{\mu\nu}= \partial_\mu A^a_\nu - \partial_\nu A^a_\mu + g_{\rm ym} f^{abc} A^b_\mu A^c_\nu$ as the anti-symmetric field strength tensor of gauge field $A^a_\mu $. Here, $g_{ym}$ is the YM coupling constant and $f^{abc}$ are the structure constants of Lie algebra $\mathfrak{su}(N)$. Here, Greek indices represent the space-time coordinates. Among Latin indices, $a,b,c,...$ represent the internal indices of Lie algebra $\mathfrak{su}(N)$ and $i,j,k,l,...$ represents the spatial coordinates. In this paper, we are restricting to the $SU(2)$ Lie group. In this case, the Latin indices $a,b,c,..$ and spatial indices $i,j,k,...$ restricts to $1,2,3$, and the structure constants become Levi-Civitia tensor, i.e, $f^{abc} = \epsilon^{abc}$. 

The equations of motion corresponding to the above action for $SU(2)$ are given by  
\begin{equation}{\label{eq:YMeq}}
    \nabla_\mu F^{a \mu\nu} + g_{ym} \  \epsilon^{abc}\  A_{\mu}^{b}\  F^{c\mu\nu} = 0,
\end{equation}
where $\nabla_{\mu}$ is the covariant derivative. In FLRW and Bianchi spacetimes, they are affected by the cosmic expansion isotropically and anisotropically, respectively. 

For the flat FLRW spacetime, the metric in Cartesian coordinates is given by 
\begin{equation}{\label{eq:flatFLRW}}
    ds^2=-dt^2 + a^2(t) \left[dx^2+dy^2+dz^2\right].
\end{equation}

Considering the observations of large-scale homogenity and isotropy of the universe, one can assume the gauge fields agree to it in at least as an approximation. It means the gauge field configuration should also be invariant under translations and rotations in comoving coordinates. Since the non-Abelian gauge field also carry internal group indices, choosing an ansatz that maintains the isotropy while satisfying the YM equations is nontrivial.

A completely homogeneous and isotropic field configuration requires the gauge field components to be aligned with the spatial directions in an appropriate way. A usual choice is to set the temporal component of gauge field to zero and consider the spatial components aligned with the internal gauge indices as
\begin{equation}
    A^a_0=0,\; \; A^a_i=\delta^a_i U(t),
\end{equation}
where $U(t)$ is the spatially homogeneous and time-dependent configuration. This is possible as it was known that a $SU(2)$ YM field can be represented in terms of a homogeneous isotropic configuration parametrized by a single scalar function. It is because the $SU(2)$ group is locally isomorphic to the $SO(3)$ group of spatial rotations and their Lie algebras are same \cite{Dyadichev,Galtsov,Cembranos}. In the case of higher gauge groups $SU(N)$, additional constraints are necessary to ensure isotropy.

With the above configuration for the gauge field, the field strength tensor becomes 
\begin{equation}
    F^a_{0i}=\delta^a_i \dot{U}, {\rm and} \; F^a_{ij} = g_{ym} \epsilon_{aij} U^2,
\end{equation}
where dot represents the cosmic time derivative, i.e. $\dot{U}=dU/dt$. Then, the YM equations (Eq. \ref{eq:YMeq}) reduce to a single equation as
\begin{equation} {\label{eq:YMeqFLRW}}
    \ddot{U}(t) + H(t) \dot{U}(t) + \frac{2 g^2_{ym}}{a^2(t)} U^3(t) =0,
\end{equation}
where $H(t)=\frac{\dot{a}(t)}{a(t)}$ is the Hubble parameter. The term $H \dot{U}$ represents the damping term and the factor $2g_{ym}^2/a^2(t)$ modulates the strength of the nonlinearity. The above equation resembles a damped harmonic oscillator with a non-linear self-interaction term generated due to the non-Abelian nature of the gauge group. Unlike the Abelian case, the self-interaction term modifies the evolution of the gauge field.

Before solving the explicit configurations of the gauge field, we calculate the pressure and energy density of the YM field as
\begin{equation}
    \rho_{\rm ym}  = \frac{3}{2 a^2} \left[\dot{U}^2 + \frac{g^2_{\rm ym}}{a^2} U^4 \right], \qquad
    P_{\rm ym} = \frac{1}{2 a^2} \left[\dot{U}^2 + \frac{g^2_{\rm ym}}{a^2} U^4 \right].
\end{equation}
Then, the equation of state parameter is $w_{\rm ym}=P_{ym}/\rho_{ym} = 1/3$, which indicates the YM field behaves like a radiation field.

To obtain the exact analytical solution, we introduce the conformal time as $d\eta = dt/a(t)$ with $\dot{U}=U'/a(t)$, where $'$ represents derivative in conformal time. Then, the Eq. \ref{eq:YMeqFLRW} reduces to 
\begin{equation}{\label{eq:YMeqFLRWconfrm}}
    U''(\eta)+2g^2_{\rm ym} U^3(\eta) = 0
\end{equation}
which has a solution in terms of Jacobi Elliptic functions. We can rewrite the above equation as a total derivative 
\begin{equation}
    \frac{d}{d\eta} (U'^2 + g^2_{\rm ym} U^4) = 0.
\end{equation}
Let the conserved quantity be $\mathcal{I} = U'^2 + g^2_{ym} U^4$. Then, in conformal time, the energy density and pressure becomes
\begin{equation} {\label{eq:conserved}}
    \rho_{\rm ym} = \frac{3 \mathcal{I} }{2a^4}, \qquad P_{\rm ym} = \frac{\rho_{\rm ym}}{3}
\end{equation}
Thus, the YM energy density scales as $a^{-4}$ for all three spatially flat FLRW backgrounds considered below. The electric and magnetic contributions can vary separately as the field evolves, while their sum multiplied by $a^{4}$ is conserved. 

For $g_{ym}>0$, the nontrivial field solution of the Eq. (\ref{eq:YMeqFLRWconfrm}) is
\begin{equation}{\label{eq:YMsol}}
U(\eta) = A\ \mathrm{sn} \left[g_{\rm ym} A \eta +\phi,-1\right].
\end{equation}
where ${\rm sn}$ is the Sine Jacobi Elliptic Function \footnote{Here, the Sine Jacobi elliptic function ($y(u) =\rm{sn}(u,k^2)$) is defined as a solution of non-linear differential equation: $ \frac{d^2 y}{du^2} + (1+k^2) y- 2 k^2 y^3 =0$. It is also defined in terms of the inverses of elliptic functions as follows: $\rm{sn}(u,k^2)$ = $\sin \varphi$ where $\varphi$ satisfies the following equation: $ u = \int^\varphi_0 \frac{d\theta}{\sqrt{1-k^2 \sin^2\theta}}$} and the integration constants $A$ and $\phi$ depends on the initial conditions.

The dependence on the expansion history enters through the relation
\begin{equation}
    \eta(t) = \int \frac{ds}{a(s)}
\end{equation}

In the following subsections, we can evaluate this integral for the de Sitter (Sec: \ref{sec:desitterFLRW}), radiation-dominated (Sec: \ref{sec:radFLRW}) and matter-dominated  (Sec: \ref{sec:matFLRW}) backgrounds and express the corresponding field evolution in cosmic time.

%---------------------------------------------------
\subsection{de Sitter phase}{\label{sec:desitterFLRW}}
In this subsection, we analyze the solution of the YM equation in the de Sitter phase. During the de Sitter phase, we take the scale factor to be
\begin{equation}
    a(t)=a_0\ e^{H_{ds} t},
\end{equation}
where $H_{ds}$ is the Hubble parameter in the inflationary phase, which is a constant over this phase. Then, the YM equation becomes 
\begin{equation}{\label{eq:YMdesitter}}
     \ddot{U}(t) + H_{ds} \dot{U}(t) + 2 \frac{g^2_{\rm ym}}{a_0^2} e^{-2H_{ds}t} U^3(t) = 0,
\end{equation}
Using the conformal-time relation introduced previously, we obtain
\[
\eta(t) =-\frac{e^{-H_{ds}t}}{a_0H_{ds}}.
\]
Substituting the above expression into the general solution of the YM equation in conformal time, the exact solution in cosmic time becomes

\begin{equation}
    U(t)=A\,\operatorname{sn}\left[-
\frac{g_{\rm ym}A}{a_0H_{ds}}
\left(e^{-H_{ds}t}\right)
+\phi,\;-1
\right],
\end{equation}
where the constants \(A\) and \(\phi\) are fixed by the initial conditions. As we can see that the argument of the Jacobi elliptic function approaches a finite value as \(t\to\infty\). Consequently, the gauge potential \(U(t)\) approaches a constant whose value depends on the initial conditions. The evolution of the field is determined by the Hubble parameter, which controls the conformal-time interval available during the expansion.

\begin{figure}[ht]
    \centering
    \includegraphics[width=0.5\linewidth]{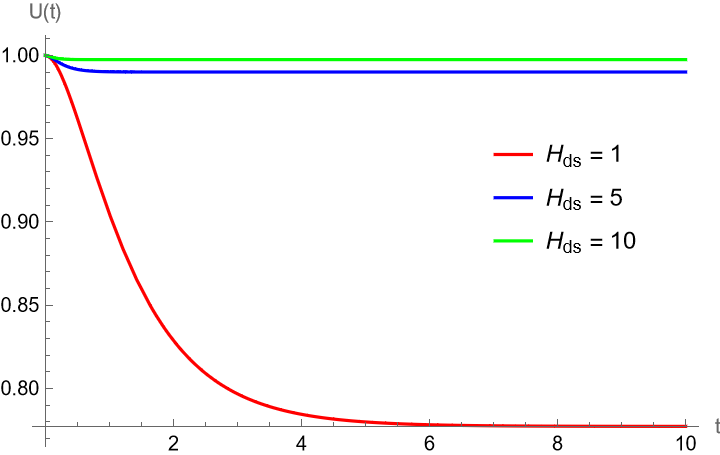}
    \caption{Evolution of the Yang–Mills gauge potential \(U(t)\) in the de Sitter background for different values of the Hubble parameter \(H_{ds}=1,5,10\). The solutions are obtained from the exact analytical expression in cosmic time, with \(g_{\rm ym}=0.5\), \(a_0=1\), and identical initial conditions \(U(0)=1\) and \(\dot U(0)=0\)}
    \label{fig:Udesitter}
\end{figure}

Fig. (\ref{fig:Udesitter}) shows the evolution of the gauge potential for different values of the de Sitter Hubble parameter, keeping the same initial conditions. We observe that \(U(t)\) decreases from its initial value and approaches a constant at late times. The change in the field amplitude becomes smaller as \(H_{ds}\) increases. This behavior can be understood from the conformal-time relation, since the available conformal-time interval is inversely proportional to \(H_{ds}\). Therefore, a larger expansion rate restricts the evolution of the gauge potential over the corresponding conformal-time interval. Although \(U(t)\) approaches a nonzero constant, the energy density of the Yang–Mills field continues to decrease with the expansion, as discussed below.

The energy density of the Yang-Mills field in the de Sitter background can be obtained directly from the conserved quantity ($\mathcal{I}$) derived in the previous section. Substituting the de Sitter scale factor into the general expression gives
\begin{equation}
\rho_{\rm ym}(t)=\frac{3\mathcal I}{2a_0^4}e^{-4H_{ds}t}.
\end{equation}
Thus, the YM energy density decreases exponentially with cosmic time, while retaining the radiation-like scaling \(\rho_{\rm ym}\propto a^{-4}\). This result is exact for the homogeneous and isotropic configuration considered here.

\begin{figure}[htbp]
    \begin{subfigure}{0.4\textwidth}
      \includegraphics[width=\textwidth]{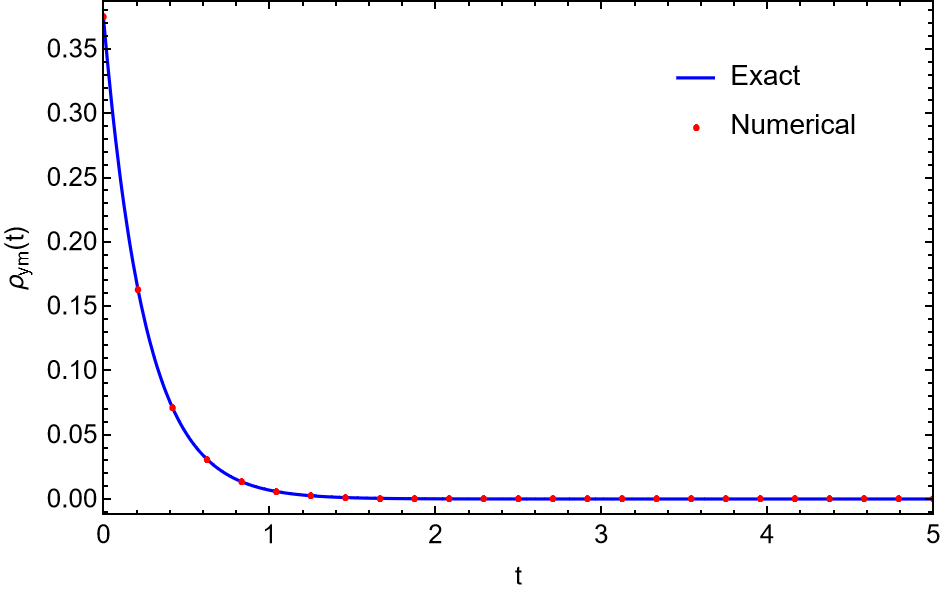}
      %\caption{$\rho_{ym}$ as a function of $t$ }
      \label{fig:rhoymd}
    \end{subfigure}
    \hfill
    \begin{subfigure}{0.4\textwidth}
      \includegraphics[width=\textwidth]{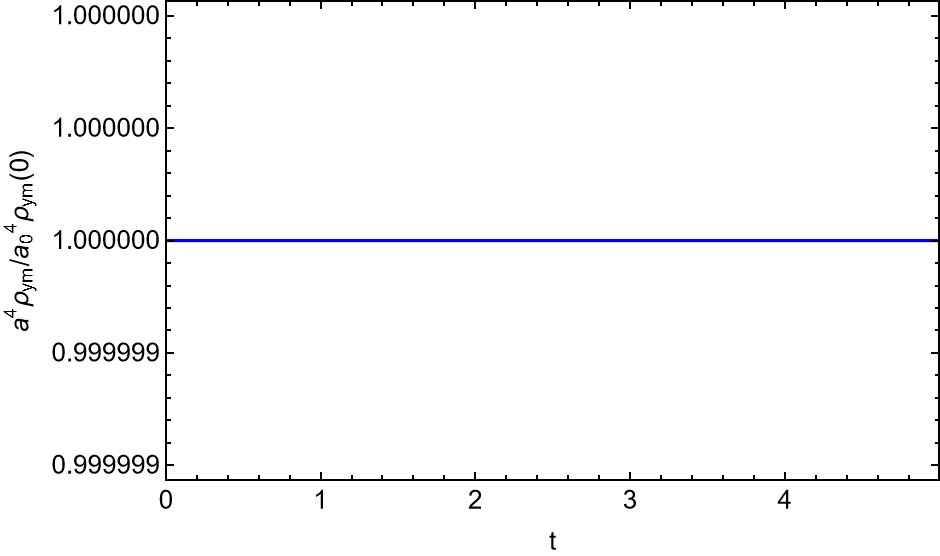}
      %\caption{$\ln \rho_{ym}$ as a function of $\ln t$ }
      \label{fig:lnrhoymd}
    \end{subfigure}
    \hfill
    \caption{Evolution of the YM energy density in the de Sitter background, comparing the numerical solution with the exact analytical result (left). Evolution of the normalized quantity \(a^4(t)\rho_{\rm ym}(t)/[a^4(0)\rho_{\rm ym}(0)]\), calculated from the numerical solution (right). We choose \(H_{ds}=1\), \(g_{\rm ym}=0.5\), \(a_0=1\), and initial conditions \(U(0)=1\) and \(\dot U(0)=0\).}
    \label{fig:EngdendeSFLRW}
\end{figure}

Fig. (\ref{fig:EngdendeSFLRW}) shows that the energy density obtained from the numerical evolution agrees with the exact analytical expression. We also examine the quantity \(a^4(t)\rho_{ym}(t)\), which is expected to remain constant from the conformal-time analysis. As shown in Fig. \ref{fig:EngdendeSFLRW}, the normalized quantity remains approximately unity throughout the numerical evolution. This confirms that the YM energy density scales as \(a^{-4}\), even during de Sitter expansion.

To relate the evolution of YM fields to the duration of inflation, we consider the number of e-folds, defined as \(N=\ln[a(t_f)/a(t_i)]\). For a de Sitter background with constant Hubble parameter, this becomes \(N=H_{ds}(t_f-t_i)\). Using the exact energy-density relation obtained above, we rewrite

\begin{equation}
\rho_{\rm ym}(N)=\rho_{\rm ym}(t_i)\ e^{-4N}.
\end{equation}
Thus, the YM energy density is exponentially diluted during de Sitter expansion. For example, after 60 e-folds, its energy density is suppressed by a factor \(e^{-240}\) relative to its initial value. For an illustrative inflationary Hubble scale of \(H_{ds}\sim10^{13}\,\mathrm{GeV}\), a duration of 50–60 e-folds corresponds to approximately \((3.29-3.95)\times10^{-36}\,\mathrm{s}\), assuming a constant Hubble parameter.

We also consider the ratio of YM energy density to the dominant vacuum energy density,
\[
R_{ym-deS}^{FLRW}=\frac{\rho_{ym}}{\rho_{deS}},
\]
where \(\rho_{deS}=3H_{ds}^2/(8\pi G)\) is constant during the de Sitter phase. Consequently,
\[
R_{ym-deS}^{FLRW}(N)
=R_{ym-deS}^{FLRW}(t_i)e^{-4N}.
\]

Therefore, an initially subdominant YM field becomes increasingly suppressed relative to the vacuum energy as inflation proceeds. This result is consistent with the assumption of negligible gravitational backreaction, provided the YM energy density is sufficiently small compared with the dominant component at the initial time. Throughout this analysis, the cosmological background is prescribed, and the coupled evolution of the YM field and spacetime geometry is not considered.

%----------------------------------------------
\subsection{Radiation-dominated phase}{\label{sec:radFLRW}}
In this section, we will discuss the solutions of YM equations in the radiation-dominated era of the early universe. It is the phase where the universe is dominated by relativistic particles, and the corresponding scale factor is given by 
\begin{equation}
    a(t) = a_0\ t^{1/2}.
\end{equation}
Then, the YM equation becomes
\begin{equation}{\label{eq:YMradFLRW}}
    \ddot{U}(t) + \frac{1}{2t} \dot{U}(t) + \frac{2g_{\rm ym}^2}{a_0^2 t}U^3(t) = 0.
\end{equation}
Using the conformal-time definition introduced earlier, we obtain $\eta(t) = \frac{2}{a_0} \sqrt{t}$. Substituting this relation into the general solution, the exact YM solution in cosmic time is
\begin{equation}
U(t)=A\,\operatorname{sn}\left[
\frac{2g_{\rm ym}A}{a_0}\sqrt{t}+\phi,-1
\right],
\end{equation}
where \(A\) and \(\phi\) are determined by the initial conditions. Unlike the de Sitter case, conformal time continues to increase as the universe expands. Therefore, the YM field undergoes oscillations that are periodic in conformal time, while their period in cosmic time increases during the expansion.

We also obtained an approximate analytical solution by treating the nonlinear coupling parameter \(k=2g_{\rm ym}^2/a_0^2\) in Eq. (\ref{eq:YMradFLRW}) perturbatively. The details of this calculation are given in Appendix \ref{app:self}, where the cosmic-time equation is transformed into a Duffing-type equation and solved up to first order in \(k\). The resulting solution is 
\begin{equation}
    U_{pert}(t) = c_1\ t^{1/2} + c_2 +  k \left[ c_3\ t^{1/2} + c_4 + K_1\ t^{5/2}+K_2\ t +K_3\ t^2 + K_4 t^{3/2} \right],
\end{equation}
where $c_1\ \&\ c_2$ are determined by the initial conditions at zeroth order. We then fix \(c_3\) and \(c_4\) by requiring the first-order correction and its cosmic-time derivative to vanish at initial time. And, $K_1,K_2,K_3$ and $K_4$ depends on $c_1$ and $c_2$.

\begin{figure}[htbp]
    \centering
    \includegraphics[width=0.8\linewidth]{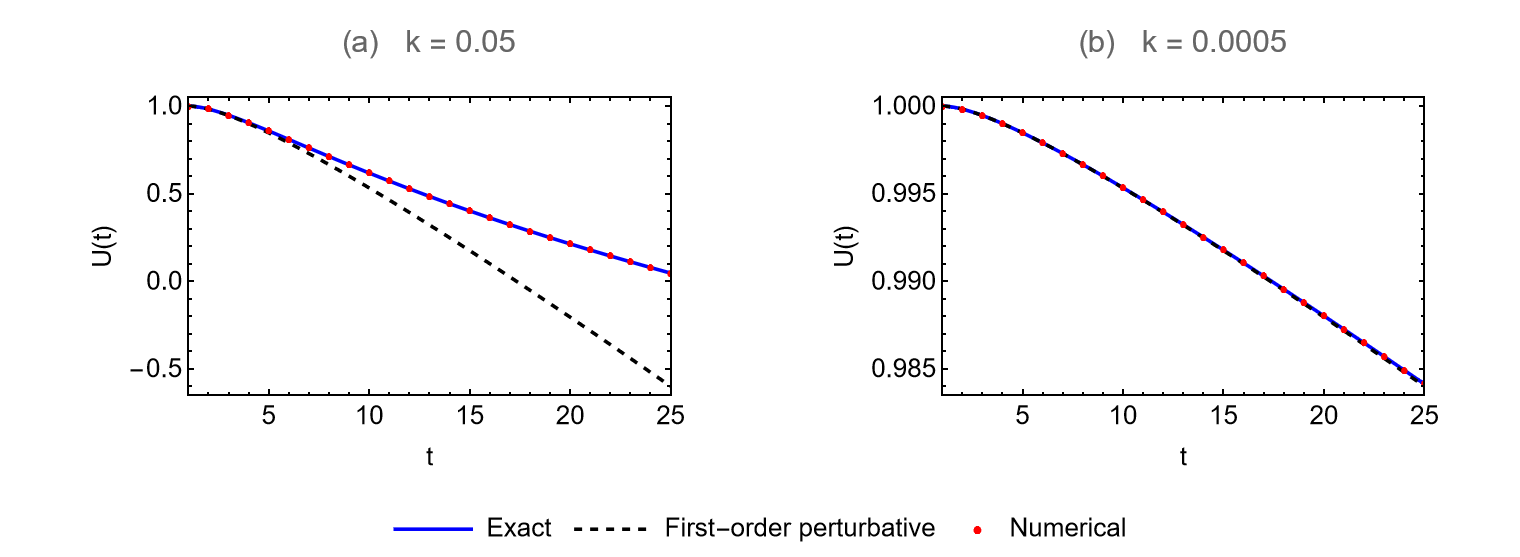}
    \caption{Comparison of the exact analytical, perturbative analytical and numerical solutions of \(U(t)\) in the radiation-dominated phase for two different values of \(k=2g_{\rm ym}^2/a_0^2\). In both cases, the initial conditions are chosen as \(U(1)=1\) and \(\dot U(1)=0\).}
    \label{fig:UradFLRWcomp}
\end{figure}

We compare the exact analytical solution with the numerical and perturbative analytical solutions in Fig. (\ref{fig:UradFLRWcomp}). We can see that the numerical solution follows the exact solution for both values of \(k\). For the larger value of $k$, the perturbative solution agrees with the exact solution at earlier times but deviates as the field evolves. For the smaller $k$ value, the perturbative solution remains in good agreement with the exact solution throughout the time interval considered. This shows that the validity of the perturbative solution depends not only on the coefficient of the nonlinear term but also on the time interval over which the evolution is considered.

We then evaluate the energy density of the YM condensate. The conformal-time field equation implies that \(\mathcal{I}\) is conserved (Eq.(\ref{eq:conserved})). It follows that \(\rho_{ym}\propto a^{-4}\), which gives \(\rho_{ym}(t)/\rho_{ym}(t_i)=(t_i/t)^2\) during radiation domination. Since the background radiation density has the same dependence on \(a\), the ratio \(\rho_{\rm ym}/\rho_{rad}\) retains its initial value. An initially subdominant YM component therefore remains subdominant throughout this phase.

%----------------------------------------------------
\subsection{Matter-dominated phase}{\label{sec:matFLRW}}
In this section, we will discuss the solutions to YM equations in the matter-dominated era of the early universe. It is the era where the universe is dominated by non-relativistic matter and the scale factor is given by 
\begin{equation}
    a(t) = a_0\ t^{2/3}.
\end{equation}
With the above scale factor, we can rewrite the YM equations as
\begin{equation}{\label{eq:YMmatFLRW}}
    \ddot{U}(t) + \frac{2}{3t} \dot{U}(t) + \frac{2g_{\rm ym}^2}{a_0^2 t^{4/3}}U^3(t) = 0.
\end{equation}
For the matter-dominated scale factor, the conformal time is
$\eta=3t^{1/3}/a_0$. Substituting this relation into the conformal-time solution YM solution (Eq. \ref{eq:YMsol})gives
\begin{equation}
    U(t) = A\,\mathrm{sn}\left[
    \frac{3g_{\mathrm{ym}}A}{a_0}t^{1/3}+\phi,-1
    \right],
\end{equation}
where $A$ and $\phi$ are fixed by the initial conditions. The elliptic phase therefore evolves as $t^{1/3}$ during matter domination, compared with $t^{1/2}$ during radiation domination.

\begin{figure}[ht]
    \centering
    \includegraphics[width=0.8\linewidth]{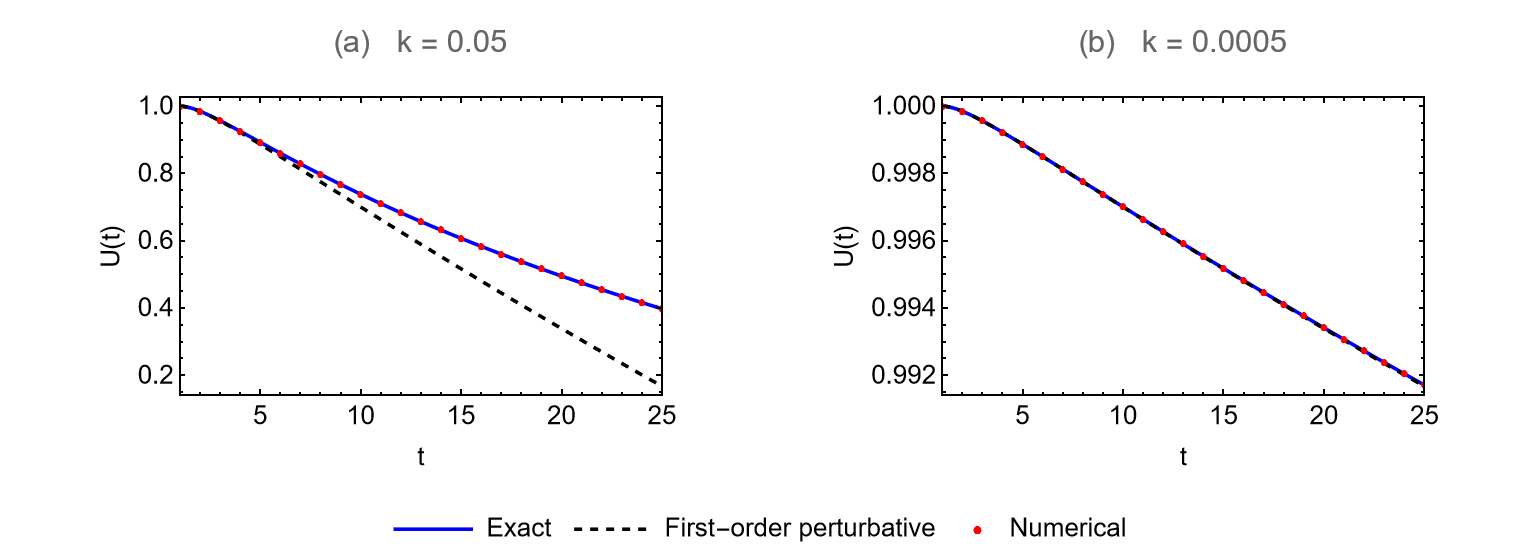}
    \caption{Evolution of \(U(t)\) in the matter-dominated era for (a) \(k=0.05\) and (b) \(k=0.0005\), with \(U(1)=1\) and \(\dot U(1)=0\). The solid curve shows the exact solution, the dashed curve gives the first-order perturbative solution, and the points show the numerical solution.}
    \label{fig:UmatFLRW}
\end{figure}

\begin{figure}[ht]
    \centering
    \includegraphics[width=0.5\linewidth]{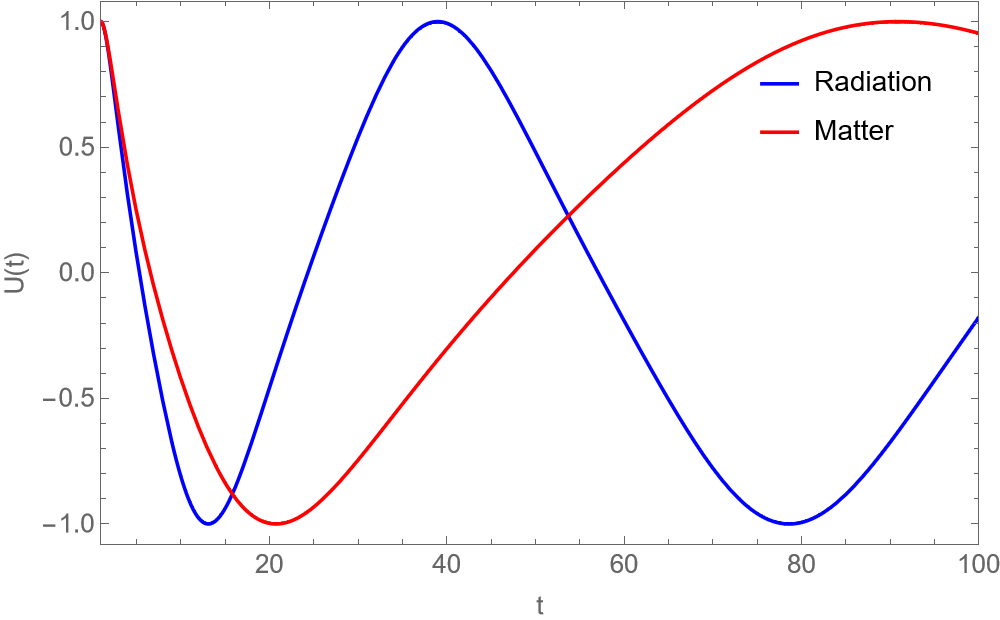}
    \caption{Evolution of \(U(t)\) in radiation-dominated (solid blue) and matter-dominated (solid Red) FLRW backgrounds. The curves show the exact solutions for \(g_{\mathrm{ym}}=0.5\), with \(a(1)=1\), \(U(1)=1\), and \(\dot U(1)=0\) in both cases.}
    \label{fig:Uradmat}
\end{figure}

We also obtained the perturbative solution in this case, which is derived in Appendix \ref{app:self}. Letting $k=2g_{\mathrm{ym}}^2/a_0^2$, we obtain the solution up to first order in $k$ as
\begin{equation}
    U_{pert}(t) = c_1\ t^{1/3} + c_2 +  k \left[ c_3\ t^{1/3} + c_4 + K_1\ t^{5/3} +K_2\ t^{2/3}+K_3\ t^{4/3} + K_4\ t \right].
\end{equation}
where the coefficients \(K_1,\ldots,K_4\) are determined by \(c_1\) and \(c_2\). We fix the integration constants by imposing the initial conditions order by order, similar as in the radiation-dominated case. Fig. (\ref{fig:UmatFLRW}) compares the first-order solution with the exact and numerical solutions for the same initial data used in Fig. (\ref{fig:UradFLRWcomp}) for two different $k$ values. For \(k=0.05\), the first-order solution underestimates \(U(t)\) toward the end of the interval. For \(k=0.0005\), the three curves agree within the interval plotted. In Fig. (\ref{fig:Uradmat}), we compare the condensate in the radiation- and matter-dominated backgrounds using the same coupling and initial conditions. Both solutions oscillate with the same amplitude. The matter-era solution reaches each turning point later in cosmic time because the elapsed conformal time, \(\int_{t_i}^{t}dt'/a(t')\), is smaller for this background with the normalization used here.
 
During matter domination, the YM energy density continues to redshift as $a^{-4}$. Using $a(t)=a_0\ t^{2/3}$, we obtain $\rho_{ym} \propto t^{-8/3}$. Since non-relativistic matter redshifts as $\rho_{\rm mat}\propto a^{-3}$, the fractional contribution of the YM field evolves as
\begin{equation}
    \frac{\rho_{ym}(t)}{\rho_{\rm mat}(t)} \propto \frac{1}{a(t)}
\end{equation}
During radiation domination, the YM energy density remains a constant fraction of the background radiation density. During matter domination, the ratio \(\rho_{\rm YM}/\rho_{\rm mat}\) decreases as \(a^{-1}\). Thus, an initially subdominant YM component becomes progressively less important as the matter-dominated expansion proceeds.

%--------------------------------------------
\subsection{Connecting with observations}{\label{sec:Observations}}

In the preceding sections, we found that the energy density of the homogeneous YM condensate scales as $a^{-4}$ in FLRW spacetime. The field equations determine this scaling, while the initial conditions fix the normalization. We now ask how large the initial YM energy density can be while remaining consistent with the observed primordial light-element abundances. For this purpose, we consider a hidden-sector YM field that is decoupled from the visible plasma and remains effectively massless and unconfined throughout big bang nucleosynthesis (BBN).

The radiation content of the universe is commonly expressed in terms of the effective number of relativistic neutrino species, $N_{\rm eff}$ \cite{NeffBBN,NeffCMB,Neffconst}. After electron-positron annihilation, this quantity is defined through
\begin{equation}
    \rho_{\rm rad}
    = \rho_\gamma \left[
        1+\frac{7}{8}\left(\frac{4}{11}\right)^{4/3}N_{\rm eff}
      \right],
    \label{eq:ym_neff_definition}
\end{equation}
where $\rho_\gamma$ is the photon energy density. The factor
$(4/11)^{4/3}$ is the fourth power of the neutrino-to-photon
temperature ratio in the instantaneous-decoupling limit. A
calculation including residual neutrino heating and finite-temperature corrections gives $N_{\rm eff}^{\rm SM}\simeq 3.043$ \cite{NeffSM}. If the YM field accounts for the additional radiation, we can write
\begin{equation}
    \rho_{\rm rad}=\rho_{\rm rad}^{\rm SM}+\rho_{\rm ym},
    \qquad
    N_{\rm eff}=N_{\rm eff}^{\rm SM}+\Delta N_{\rm eff}.
\end{equation}

During BBN, an additional radiation density increases the expansion rate at a given plasma temperature. This affects the neutron-to-proton ratio at weak freeze-out and the time available for neutron decay and nuclear reactions before the light-element abundances are fixed. Primordial helium and deuterium abundances therefore constrain the YM contribution to the expansion history over this interval \cite{Yeh2022}. Since $a^4\rho_{\rm YM}$ is conserved, we can express this constraint as an upper limit on the YM density at a specified reference temperature.

We first consider the limit at a photon temperature $T_\ast=10\,\mathrm{MeV}$. At this temperature, neutrinos are still in thermal contact with the visible plasma, so $T_\nu\simeq T_\gamma$. The energy density of one thermal neutrino flavour, including its antineutrino, is then $(7/8)\rho_\gamma$. In the BBN convention of Yeh et al. \cite{Yeh2022}, the excess radiation is expressed in units of this density as $\delta N_\nu=N_\nu-3$. Using $\rho_\gamma=(\pi^2/15)T_\gamma^4$ in natural units, the YM contribution at our reference temperature is therefore
\begin{equation}
    \rho_{\rm ym}(T_\ast)
    =\delta N_\nu\,\frac{7}{8}\rho_\gamma(T_\ast)
    =\delta N_\nu\,\frac{7\pi^2}{120}T_\ast^4 .
    \label{eq:ym_bbn_conversion}
\end{equation}

From primordial helium and deuterium abundances alone, Yeh et al. \cite{Yeh2022} obtain $N_\nu=2.889\pm0.229$, consistent with the standard value of three. For a positive excess radiation density, their analysis gives the one-sided upper limit $\delta N_\nu<0.407$ at $95.45\%$ confidence. Assigning the full allowed excess to the YM field gives
\begin{equation}
    \rho_{\rm ym}(T_\ast)<2.34\times10^3\,\mathrm{MeV}^4,
    \qquad T_\ast=10\,\mathrm{MeV}.
    \label{eq:ym_bbn_bound}
\end{equation}

We use \(T_*=10\,\mathrm{MeV}\) as a reference temperature. At this epoch, photons and neutrinos share a common temperature, which allows us to express the BBN limit directly in terms of the photon energy density. To apply this limit to the initial data of the YM field, let \(a_*\) denote the scale factor at \(T_*\), and let \(a_i=a(t_i)\) denote its value at the initial time chosen for the field evolution. Since \(\rho_{\rm YM}a^4\) is constant, the allowed initial energy density satisfies
\begin{equation}{\label{eq:ym_bbn_bound_Ti}}
    \rho_{\rm ym}(t_i)
< 2.34\times10^3\,\mathrm{MeV}^4
\left(\frac{a_*}{a_i}\right)^4 .
\end{equation}
Thus, choosing an earlier initial time gives a larger upper limit on the physical energy density, while the BBN constraint on \(a_i^4\rho_{\rm YM}(t_i)\) remains the same.

At the chosen initial epoch, the field and its conformal-time
derivative determine the YM density through
\begin{equation}
    \rho_{\rm ym}(T_i)
    =\frac{3}{2a_i^4}
      \left[(U'_i)^2+g_{\rm ym}^2 U_i^4\right].
    \label{eq:ym_initial_density}
\end{equation}
Thus, for a given coupling $g_{\rm ym}$ and initial epoch $T_i$, Eq. \eqref{eq:ym_bbn_bound_Ti} constrains the allowed combination of $U_i$ and $U'_i$. Choosing a different initial temperature expresses the same BBN bound at a different point in the evolution of the decoupled condensate.

%--------------------------------------------
\subsection{Summary}
We studied the evolution of a homogeneous, isotropic YM condensate on prescribed FLRW backgrounds during the de Sitter, radiation-dominated, and matter-dominated eras. In conformal time, the classical YM equation has the same form in all three cases and admits an exact solution in terms of a Jacobi elliptic function. The expansion history enters through the relation \(d\eta=dt/a(t)\), which gives a different evolution of \(U(t)\) in cosmic time for each era. We expressed the solutions in cosmic time to facilitate comparison with the Bianchi I solutions in the next section. For the radiation- and matter-dominated eras, we also compared the first-order perturbative solutions with the exact and numerical solutions for the same initial data.

Despite the differences in \(U(t)\), the condensate satisfies \(p_{\rm ym}=\rho_{\rm ym}/3\) and \(\rho_{\rm ym}\propto a^{-4}\) in all three backgrounds. During the de Sitter phase, its energy density therefore decays as \(e^{-4H_{ds}(t-t_i)}\) relative to its value at \(t_i\). During radiation domination, the YM energy density remains a constant fraction of the radiation density for the background considered here. We used the BBN limit on extra radiation to constrain this fraction and hence the allowed initial energy density of a decoupled YM condensate. During matter domination, \(\rho_{\rm ym}/\rho_{\rm mat}\propto a^{-1}\), so the condensate becomes progressively less important relative to matter.

Throughout this analysis, we neglected the backreaction of the YM field on the expansion. We now use the FLRW solution as a reference for the Bianchi I calculation, where we can follow the three condensate components separately and examine whether their directional pressures remain equal.

%---------------------------------------------------
\section{Yang-Mills fields in Bianchi I spacetime}{\label{sec:YMBianchi}}
In Section \ref{sec:YMFLRW}, we considered an isotropic YM condensate in a spatially flat FLRW spacetime. The three spatial gauge-field components were then described by a single function \(U(t)\), and the pressure was the same in every direction. We now relax these assumptions to examine how the individual condensate components evolve and under what conditions their pressures differ. For this purpose, we consider a Bianchi I spacetime \cite{Bianchi} with a metric
\begin{equation}
ds^2=-dt^2+a_1^2(t)\,dx^2+a_2^2(t)\,dy^2+a_3^2(t)\,dz^2 .
\end{equation}
where $a_1(t)$, $a_2(t)$ and $a_3(t)$ are the scale factors along the three spatial directions. The directional expansion rates are \(H_i=\dot a_i/a_i\). The expansion is anisotropic whenever these rates differ. As in Section \ref{sec:YMFLRW}, we prescribe the background evolution and neglect the backreaction of the YM field.

We work in temporal gauge, \(A_0^a=0\), and choose a homogeneous diagonal \(SU(2)\) configuration, \(A_i^a=\delta_i^a U_i(t)\), with no sum over \(i\). This ansatz assigns an independent amplitude to each spatial direction. It includes the isotropic configuration of Section \ref{sec:YMFLRW} when \(a_1=a_2=a_3=a\) and \(U_1=U_2=U_3=U\). The functions \(U_i(t)\) are the spatial components of the gauge potential in the coordinate basis. To compare the condensate along the three directions, we use the orthonormal frame of a comoving observer. For the Bianchi I metric, the unit vector along the \(i\)-th spatial direction is \(e_{\hat i}=\frac{1}{a_i(t)}\partial_i\). The corresponding component of the gauge potential is therefore
\begin{equation}
    A_{\hat i}^{\,a}=\frac{A_i^{\,a}}{a_i(t)}
    =\delta_i^{\,a}\frac{U_i(t)}{a_i(t)}
    \qquad \text{(no sum over \(i\))}.
\end{equation}
In the isotropic FLRW configuration of Section \ref{sec:YMFLRW}, all three directional amplitudes in this frame reduce to \(U(t)/a(t)\). When the scale factors differ, equal coordinate amplitudes can correspond to unequal orthonormal amplitudes. We evolve the coordinate components \(U_i\) and use \(U_i/a_i\) when comparing the initial condensate configurations.

Substitution into the YM equations (Eq. (\ref{eq:YMeq})) gives the three coupled equations below:

\begin{subequations} \label{eq:YMeqBianchi}
\begin{align}
  \ddot{U}_1 + (-H_1 + H_2 + H_3)\ \dot{U}_1 + g_{ym}^2 U_1 \left( \frac{U_2^2}{a_2^2} + \frac{U_3^2}{a_3^2} \right) & = 0,\\
    \ddot{U}_2 + (H_1 - H_2 + H_3)\ \dot{U}_2 + g_{ym}^2 U_2 \left( \frac{U_1^2}{a_1^2} + \frac{U_3^2}{a_3^2} \right) & = 0,\\
    \ddot{U}_3 + (H_1 + H_2 - H_3)\ \dot{U}_3 + g_{ym}^2 U_3 \left( \frac{U_1^2}{a_1^2} + \frac{U_2^2}{a_2^2} \right) & = 0.
\end{align}
\end{subequations}
In the isotropic limit, all three equations reduce to \(\ddot U+H\ \dot U+2g_{\rm ym}^2U^3/a^2=0\), recovering the FLRW equation of Section \ref{sec:YMFLRW}.

For the homogeneous diagonal gauge-field configuration considered here, the YM energy–momentum tensor is also diagonal. We write its mixed components as \(T^\mu{}_\nu=\operatorname{diag}(-\rho_{\rm ym},P_x,P_y,P_z)\), where \(P_x,P_y,P_z\) are the pressures along the three spatial directions. The three condensate amplitudes evolve according to Eqs. (\ref{eq:YMeqBianchi}), and their contributions to each directional pressure are given by 

\begin{subequations}{\label{eq:YMBianchiPress}}
\begin{align}
  \rho_{ym} & = \frac12 \left(\frac{\dot{U}_1^2}{a_1^2} + \frac{\dot{U}_2^2}{a_2^2} + \frac{\dot{U}_3^2}{a_3^2} \right) + \frac{g^2_{ym}}{2} \left(\frac{U_1^2 U_2^2}{a_1^2 a_2^2} + \frac{U_1^2 U_3^2}{a_1^2 a_3^2} + \frac{U_2^2 U_3^2}{a_2^2 a_3^2} \right), \\
    P_x  & =  \frac12 \left(-\frac{\dot{U}_1^2}{a_1^2} + \frac{\dot{U}_2^2}{a_2^2} + \frac{\dot{U}_3^2}{a_3^2} \right) + \frac{g^2_{ym}}{2} \left(\frac{U_1^2 U_2^2}{a_1^2 a_2^2} + \frac{U_1^2 U_3^2}{a_1^2 a_3^2} - \frac{U_2^2 U_3^2}{a_2^2 a_3^2} \right),\\
    P_y & =  \frac12 \left(\frac{\dot{U}_1^2}{a_1^2} - \frac{\dot{U}_2^2}{a_2^2} + \frac{\dot{U}_3^2}{a_3^2} \right) + \frac{g^2_{ym}}{2} \left(\frac{U_1^2 U_2^2}{a_1^2 a_2^2} - \frac{U_1^2 U_3^2}{a_1^2 a_3^2} + \frac{U_2^2 U_3^2}{a_2^2 a_3^2} \right),\\
    P_z & =  \frac12 \left(\frac{\dot{U}_1^2}{a_1^2} + \frac{\dot{U}_2^2}{a_2^2} - \frac{\dot{U}_3^2}{a_3^2} \right) + \frac{g^2_{ym}}{2} \left(-\frac{U_1^2 U_2^2}{a_1^2 a_2^2} + \frac{U_1^2 U_3^2}{a_1^2 a_3^2} + \frac{U_2^2 U_3^2}{a_2^2 a_3^2} \right).
\end{align}
\end{subequations}
To compare the directional pressures with the FLRW result, we define directional equation of state parameter as 
\begin{equation}
w_i=\frac{P_i}{\rho_{\rm ym}},\qquad i=x,y,z,
\end{equation}
and introduce the mean pressure and its corresponding equation-of-state parameter,
\begin{equation}
P_{\rm eff}=\frac{P_x+P_y+P_z}{3},
\qquad
w_{\rm eff}=\frac{P_{\rm eff}}{\rho_{\rm ym}}.
\end{equation}
Adding the pressures in Eqs. (\ref{eq:YMBianchiPress}) gives \(P_x+P_y+P_z=\rho_{\rm ym}\), as required by the tracelessness of the classical YM energy-momentum tensor. Hence, \(w_{\rm eff}=1/3\) throughout the evolution, even when the three directional pressures differ.

To quantify how far the YM pressure departs from isotropy, we use the normalized pressure difference as
\begin{equation}
\Delta P=
\frac{|P_x-P_y|+|P_y-P_z|+|P_z-P_x|}
{3P_{\rm eff}}.
\end{equation}
Since \(3P_{\rm eff}=\rho_{\rm YM}\), this quantity measures the pressure differences relative to the instantaneous YM energy density. This normalization is important in an expanding universe: the absolute pressure differences can become small simply because the condensate energy density decreases. A decrease of \(\Delta P\) toward zero shows that the pressures are also approaching equality relative to the energy density. Thus, \(\Delta P\) characterizes the isotropy of the condensate stress, while the directional Hubble rates characterize the isotropy of the background expansion.

The directional pressures also enter the evolution of the YM energy density. For the separately conserved YM field, the time component of \(\nabla_\mu T^{\mu\nu}_{\rm YM}=0\) gives
\begin{equation}
\dot{\rho}_{\rm ym}
+\sum_{i=1}^{3}H_i(\rho_{\rm ym}+P_i)=0,
\end{equation}
where \(P_1=P_x\), \(P_2=P_y\), and \(P_3=P_z\). Writing \( \bar{H} =(H_1+H_2+H_3)/3\) and using \(P_{\rm eff}=\rho_{\rm ym}/3\), we obtain
\begin{equation}
\dot{\rho}_{\rm ym}+4\bar H\rho_{\rm ym}
=-\sum_{i=1}^{3}(H_i-\bar H)(P_i-P_{\rm eff}).
\end{equation}
This relation helps distinguish the two backgrounds considered below. In Case I, the three scale factors are proportional to a common \(a(t)\), so \(H_i=\bar H\) and \(\rho_{\rm ym}\propto a^{-4}\) exactly, even if the directional pressures differ. In Case II, the directional expansion rates can differ, and the term on the right determines how the dilution of the condensate departs from the FLRW result.

The FLRW calculation showed that an isotropic YM condensate dilutes as radiation. We now investigate how much this density scaling tells us about the individual directional pressures. We first consider proportional scale factors, for which the expansion is shear-free, and follow a condensate whose initial pressures are unequal. We then consider scale factors with constant additive offsets, for which the directional expansion rates differ. In this second case, we initialize the condensate with equal physical field strengths and compare it with the isotropic solution on the shear-free background. This allows us to determine whether directional expansion alone can generate a pressure difference and how closely the total YM energy density continues to follow radiation-like dilution.

%------------------------------------------------------
\subsection{Case I}{\label{sec:caseI}}
Following Ref. \cite{Bianchiscale}, we first consider the directional scale factors
\begin{equation}
a_1(t)=a(t),\qquad a_2(t)=\alpha\ a(t),\qquad a_3(t)=\beta\ a(t),
\end{equation}
where \(\alpha\) and \(\beta\) are positive constants. Since the ratios of the scale factors are constant, the three directions expand at the same rate,
\[
H_1=H_2=H_3=\frac{\dot a}{a}\equiv H.
\]
One can see that the constant rescalings \(Y=\alpha\ y\) and \(Z=\beta\ z\) bring the spatial metric to the flat FLRW form. We use this case to examine the evolution of a condensate with three independent field components on a background with vanishing shear. In their comparison with \(H(z)\) data, the authors \cite{Bianchiscale} reported a range \(0.6\leq\alpha\beta\leq1.21\) and adopted \(\alpha\beta=0.86275\) in their subsequent analysis. Here, we use \((\alpha,\beta)=(1/2,2)\) for the numerical examples. This choice lies within their reported range. For equal initial coordinate amplitudes, this choice gives orthonormal condensate amplitudes in the ratio \(1:2:1/2\). The background expansion remains shear-free for every positive choice of \(\alpha\) and \(\beta\).

Substituting these scale factors into the YM equations, we obtain the following equations for \(U_1,U_2,U_3\).

\begin{subequations}{\label{eq:YMeqBcase1a}}
    \begin{align}
    \ddot{U}_1 + H\ \dot{U}_1 + \frac{g_{\rm ym}^2}{a^2} U_1 \left(\frac{U_2^2}{\alpha^2} + \frac{U_3^2}{\beta^2}\right) & = 0,\\
    \ddot{U}_2 + H\ \dot{U}_2 + \frac{g_{\rm ym}^2}{a^2} U_2 \left(U_1^2 + \frac{U_3^2}{\beta^2}\right) & = 0,\\
    \ddot{U}_3 + H\ \dot{U}_3 + \frac{g_{\rm ym}^2}{a^2} U_3 \left(U_1^2 + \frac{U_2^2}{\alpha^2}\right) & = 0.
\end{align}
\end{subequations}

The interpretation of \(\alpha\) and \(\beta\) in these equations depends on how the initial field components are specified. In the orthonormal frame, the components of the gauge potential become \(U_1,\ U_2/\alpha,\ U_3/\beta\). Thus, setting \(U_1=U_2=U_3\) initially with zero initial velocities, as we do below, generally gives unequal initial amplitudes in an orthonormal frame. Varying \(\alpha\) and \(\beta\) by keeping the gauge field components initially equal allows us to compare different initial condensate configurations on the same isotropically expanding background.

One result follows before solving for the individual fields. Since the directional Hubble rates are equal and \(P_x+P_y+P_z=\rho_{\rm ym}\), energy conservation gives
\begin{equation}
\dot\rho_{\rm ym}+4H\rho_{\rm ym}=0,\qquad
\rho_{\rm ym}(t)=\rho_{\rm ym}(t_i)
\left[\frac{a(t_i)}{a(t)}\right]^4 .
\end{equation}
The initial field configuration fixes the normalization of the energy density and can give rise to unequal directional pressures. The dilution law is common to all these configurations. In the following, we examine the field components and their pressures for the same de Sitter, radiation-dominated, and matter-dominated backgrounds considered in Section \ref{sec:YMFLRW}.

It is useful to identify an isotropic reference solution for the comparison with Case II. Define \(V_1=U_1\), \(V_2=U_2/\alpha\), and \(V_3=U_3/\beta\), so that the gauge amplitudes in an orthonormal frame are \(V_i/a\). The Case I equations then become
\begin{equation}
    \ddot V_i+H\ \dot V_i+
    \frac{g_{\rm ym}^2}{a^2}V_i(V_j^2+V_k^2)=0,
    \qquad (i,j,k)\ \text{cyclic}.
\end{equation}
For equal initial orthonormal amplitudes and vanishing initial
electric field, the three \(V_i\) have identical initial data.
Taking \(V_1=V_2=V_3=V(t)\) satisfies all three equations, with \(V(t)\) obeying the isotropic FLRW equation derived in Section \ref{sec:YMFLRW}. By uniqueness, this equality holds throughout the evolution. The directional pressures therefore remain equal and \(\Delta P(t)=0\) in each of the three expansion eras.

%---------------------------------------------------
\subsubsection{de Sitter phase}
\label{sec:caseI-deSitter}

\begin{figure}[htbp]
    \centering
    \begin{minipage}[t]{0.48\linewidth}
        \centering
        \includegraphics[width=\linewidth]{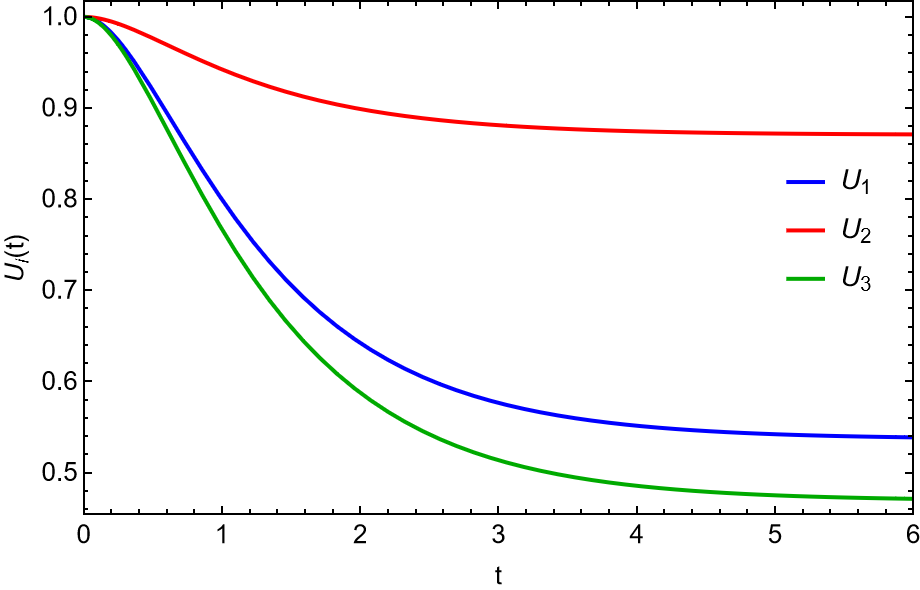}
        \par\smallskip (a)
    \end{minipage}
    \hfill
    \begin{minipage}[t]{0.48\linewidth}
        \centering
        \includegraphics[width=\linewidth]{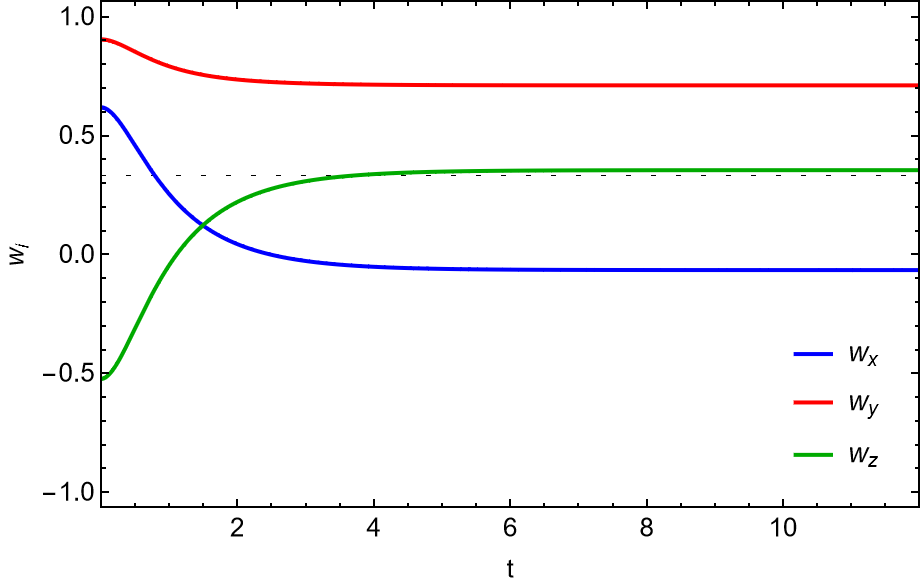}
        \par\smallskip (b)
    \end{minipage}
    \caption{Evolution of the YM condensate during the de Sitter phase
    of Case~I for \(\alpha=1/2\) and \(\beta=2\).
    Panel (a) shows the coordinate amplitudes \(U_1,U_2,U_3\).
    Panel (b) shows the directional pressure ratios
    \(w_i=P_i/\rho_{\rm ym}\) over a longer time interval to display
    their late-time behaviour. The horizontal dotted line marks
    \(w=1/3\). We use \(a_0=H_{\rm ds}=1\) and \(g_{\rm ym}=1/2\),
    with \(U_i(0)=1\) and \(\dot U_i(0)=0\).}
    \label{fig:caseI-deSitter}
\end{figure}

For the de Sitter phase, we take \(a(t)=a_0\ e^{H_{\rm ds}t}\), so that the three directional Hubble rates are equal to \(H_{\rm ds}\). We first solve the coupled YM equations with \(U_i(0)=1\) and \(\dot U_i(0)=0\) for each component. With these initial data, two choices of the scale-factor parameters give exact relations between the solutions. For \(\alpha=1\), the equations are invariant under interchange of the first two components, giving \(U_1(t)=U_2(t)\). Similarly, for \(\alpha=\beta\), we obtain \(U_2(t)=U_3(t)\). To examine a case in which the three components evolve differently, we choose \(\alpha=1/2\) and \(\beta=2\). Fig. (\ref{fig:caseI-deSitter}) shows the resulting field amplitudes and directional pressure ratios.

Although the three coordinate amplitudes start from the same value, the corresponding components in an orthonormal frame, \(U_i(0)/a_i(0)\), are in the ratio \(1:2:1/2\). The nonlinear interaction terms therefore give the three components different initial accelerations. As seen in panel (a) of Fig. (\ref{fig:caseI-deSitter}), \(U_3\) initially decreases most rapidly, while \(U_2\) changes least over the interval shown. This separation occurs even though the background expands at the same rate in all three directions.

The conservation law derived in Sec. \ref{sec:caseI} gives the energy density throughout this phase,
\begin{equation}
    \rho_{\rm ym}(t)=\rho_{\rm ym}(0)\ e^{-4H_{\rm ds}t}.
\end{equation}
Since the vacuum energy density is constant, the fraction
\(\rho_{\rm ym}/\rho_{\rm vac}\) decreases by the same exponential factor. Panel (b) of Fig. (\ref{fig:caseI-deSitter}) shows how the stress is distributed among the three
directions during this dilution. Initially \(P_z\) is negative, while \(P_x\) and \(P_y\) are positive. During the evolution, \(P_z\) becomes positive and \(P_x\) becomes negative, while \(P_y\) remains positive. Their sum satisfies \(P_x+P_y+P_z=\rho_{\rm ym}\) throughout.

As we can see the directional ratios approach a constant value at the end of interval, this can be understood from the conformal time available during de Sitter expansion,
\[
    \eta(t)-\eta(0)=\frac{1-e^{-H_{\rm ds}t}}{a_0H_{\rm ds}}.
\]
Thus, even as \(t\to\infty\), the condensate evolves over a finite conformal-time interval. The common dilution factor \(a^{-4}\) cancels in \(P_i/\rho_{\rm ym}\), and the limiting ratios are determined by the condensate at the end of this interval. For the configuration in Fig. (\ref{fig:caseI-deSitter}), the numerical solution gives a late-time
normalized pressure difference of \(\Delta P\simeq1.55\). The absolute pressure differences decay, while their size relative to the YM energy density remains finite.

To examine the dependence on the initial condensate, we repeated the calculation at the same initial YM energy density and with vanishing initial velocities, choosing the orthonormal gauge amplitudes in the ratio \(1:1:1.1\). In this case all three late-time directional pressures are positive, and the normalized pressure difference approaches the smaller value \(\Delta P\simeq0.10\).

%----------------------------------------------------
\subsubsection{Radiation-dominated era}
\label{sec:caseI-radiation}

\begin{figure}[ht]
    \centering
    \begin{minipage}[t]{0.48\linewidth}
        \centering
        \includegraphics[width=\linewidth]{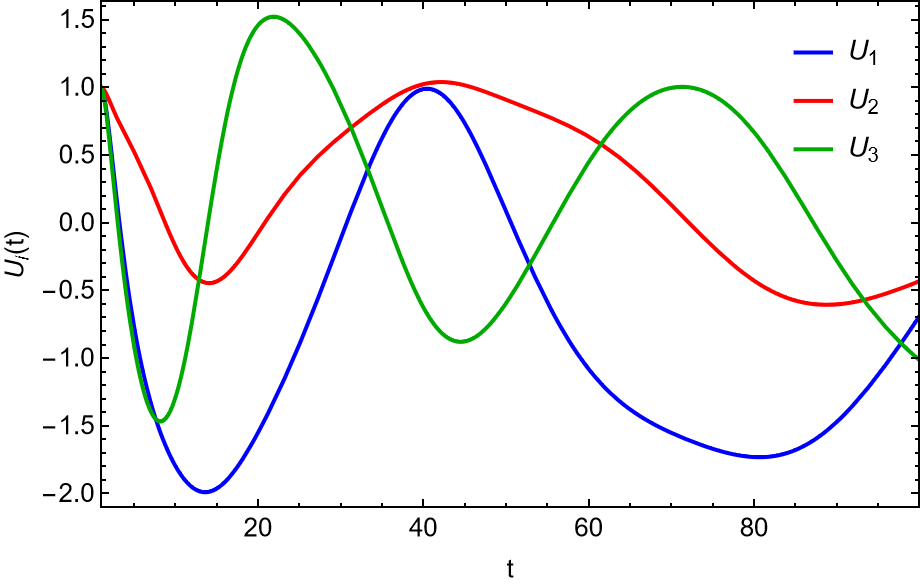}
        \par\smallskip (a)
    \end{minipage}
    \hfill
    \begin{minipage}[t]{0.48\linewidth}
        \centering
        \includegraphics[width=\linewidth]{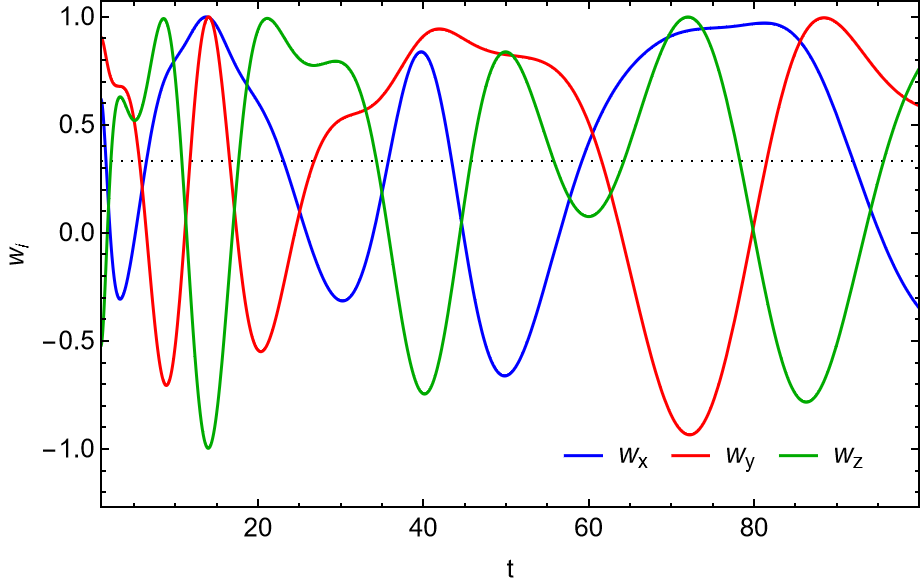}
        \par\smallskip (b)
    \end{minipage}
    \caption{Evolution of the YM condensate during radiation
    domination in Case~I. Panel (a) shows the coordinate amplitudes
    \(U_1,U_2,U_3\), and panel (b) shows the directional pressure
    ratios \(w_i=P_i/\rho_{\rm YM}\) over the same time interval.
    The horizontal line in panel (b) marks \(w=1/3\).
    We use \(\alpha=1/2\), \(\beta=2\), and \(g_{\rm YM}=1/2\),
    with \(a(t_i)=1\), \(U_i(t_i)=1\), and \(\dot U_i(t_i)=0\)
    at \(t_i=1\).}
    \label{fig:caseI-radiation}
\end{figure}

During radiation domination, we take \(a(t)=a(t_i)(t/t_i)^{1/2}\), so that \(H=1/(2t)\). We consider the same condensate initial data as in de Sitter case, \(U_i(t_i)=1\) and \(\dot U_i(t_i)=0\), with \(\alpha=1/2\), \(\beta=2\), and \(g_{\rm ym}=1/2\). And, we use the \(t_i=1\) and normalize \(a(t_i)=1\). The initial field components in an orthonormal frame and the initial YM energy density are therefore the same in the two runs. Fig. (\ref{fig:caseI-radiation}) shows the evolution of the field amplitudes and the corresponding directional pressure ratios.

As shown in panel (a), the three field amplitudes separate from their common initial value and cross zero at different times. Panel (b) shows that each directional pressure also changes sign during the evolution, without stabilizing at some fixed values. The ratios \(P_i/\rho_{\rm ym}\) continue to vary throughout the interval shown, while their mean remains equal to \(1/3\).

The difference from the de Sitter run can be understood from the relation between cosmic time and conformal time. For the matched initial data used here, the Case~I field equations give the same trajectory as a function of elapsed conformal time in both eras. With \(t_i=a(t_i)=1\), the elapsed conformal time during radiation domination is
\[
    \eta(t)-\eta(t_i)=2(\sqrt{t}-1).
\]
In the de Sitter run with \(a(0)=H_{\rm ds}=1\), the elapsed
conformal time approaches unity as \(t\to\infty\). The radiation run reaches that same point at \(t=9/4\) and then continues along the field trajectory. This accounts for the continued variation of the directional pressure ratios beyond the values approached in the de Sitter run.

Despite this redistribution of the directional stresses, the total YM energy density obeys the Case~I dilution law,
\begin{equation}
    \rho_{\rm ym}(t)
    =\rho_{\rm ym}(t_i)
      \left[\frac{a(t_i)}{a(t)}\right]^4
    =\rho_{\rm ym}(t_i)\left(\frac{t_i}{t}\right)^2 .
\end{equation}
The background radiation density has the same dependence on the scale factor. Hence, the YM fraction retains its initial value, $ \frac{\rho_{\rm YM}(t)}{\rho_{\rm rad}(t)}
    =\frac{\rho_{\rm YM}(t_i)}{\rho_{\rm rad}(t_i)} $.

%---------------------------------------------------
\subsubsection{Matter-dominated era}
\label{sec:caseI-matter}

During matter domination, we take \(a(t)=(t/t_i)^{2/3}\), so that \(H=2/(3t)\). To compare with the radiation-dominated case, we again set \(t_i=a(t_i)=1\) and choose \(\alpha=1/2\), \(\beta=2\), and \(g_{\rm ym}=1/2\). We use the same initial condensate, with \(U_i(t_i)=1\) and \(\dot U_i(t_i)=0\) for all three components.

In Case I, the equations for \(U_i\), when written in conformal time, have the same form in both eras. Since the initial amplitudes and their conformal-time derivatives also agree, the field components follow the same solutions as functions of elapsed conformal time. The difference enters when we express these solutions in cosmic time. For our normalization, the elapsed conformal times measured from
\(t_i=1\) are
\[
    \Delta\eta_{\rm mat}(t)=3\bigl(t^{1/3}-1\bigr),
    \qquad
    \Delta\eta_{\rm rad}(t)=2\bigl(t^{1/2}-1\bigr).
\]
Conformal time accumulates more slowly during matter domination. The field amplitudes therefore undergo the same sequence of zero crossings shown in Fig.~\ref{fig:caseI-radiation}, with each crossing occurring later in cosmic time. The same comparison applies to the directional pressure ratios \(w_i=P_i/\rho_{\rm ym}\), since the common dilution factor \(a^{-4}\) cancels in each ratio.

Although the condensate follows the same evolution in conformal time, its contribution relative to the dominant component changes. The YM energy density continues to scale as \(a^{-4}\), giving
\[
    \rho_{\rm ym}(t)
    =\rho_{\rm ym}(t_i)
     \left(\frac{t_i}{t}\right)^{8/3}.
\]
Since the background matter density scales as \(a^{-3}\), we obtain
\begin{equation}
    \frac{\rho_{\rm ym}(t)}{\rho_{\rm mat}(t)}
    =
    \frac{\rho_{\rm ym}(t_i)}{\rho_{\rm mat}(t_i)}
    \frac{a(t_i)}{a(t)}
    =
    \frac{\rho_{\rm ym}(t_i)}{\rho_{\rm mat}(t_i)}
    \left(\frac{t_i}{t}\right)^{2/3}.
\end{equation}
Thus, the condensate retains a constant fraction of the background radiation density during radiation domination, while its contribution relative to matter decreases as \(a^{-1}\) during matter domination.

%----------------------------------------------------
\subsection{Case II: Additive scale factors}
\label{sec:caseII}

In Case I, the directional scale factors remain proportional, and the three directions expand at the same rate. We now consider the second choice of scale factors as introduced in \cite{Bianchiscale},
\begin{equation}
    a_1(t)=a(t),\qquad a_2(t)=a(t)+\delta,\qquad
    a_3(t)=a(t)+\gamma,
\end{equation}
where \(\delta\) and \(\gamma\) are constant offsets. The ratios \(a_2/a_1\) and \(a_3/a_1\) now vary with time. We use this background to examine whether directional expansion generates a pressure difference in a YM condensate whose pressures are initially equal.

Writing \(f_\delta=1+\delta/a\) and \(f_\gamma=1+\gamma/a\), the
directional and mean Hubble rates are
\begin{equation}
    H_1=\frac{\dot a}{a},\qquad H_2=\frac{H_1}{f_\delta},\qquad
    H_3=\frac{H_1}{f_\gamma},\qquad
    \bar H=\frac{H_1+H_2+H_3}{3}.
\end{equation}
The fractional differences relative to the first direction are
\begin{equation}
    \frac{H_1-H_2}{H_1}=\frac{\delta}{a+\delta},
    \qquad
    \frac{H_1-H_3}{H_1}=\frac{\gamma}{a+\gamma}.
\end{equation}
For positive offsets, both differences decrease as \(a(t)\) grows.

Motivated by the comparison with \(H(z)\) data in \cite{Bianchiscale}, we adopt the offset magnitudes, assigning \(\delta=0.001\) to the \(y\)-direction and \(\gamma=0.0095\) to the \(z\)-direction. We normalize \(a(t_i)=1\) at the start of each run. In this normalization, \(H_2(t_i)\) and \(H_3(t_i)\) are approximately \(0.10\%\) and \(0.94\%\) below \(H_1(t_i)\), respectively. Substitution of these scale factors into the YM equations gives the following system for \(U_1,U_2,U_3\).

Then, the YM equations become as 
\begin{subequations}{\label{eq:YMeqcaseII}}
    \begin{align}
     \ddot{U}_1 + H_1 \left(-1 + \frac{1}{f_\delta} + \frac{1}{f_\gamma} \right) \dot{U}_1 + \frac{g_{ym}^2}{a^2} U_1 \left(\frac{U_2^2}{f_\delta^2} + \frac{U_3^2}{f_\gamma^2}\right) & = 0,\\
    \ddot{U}_2 + H_1 \left(1 - \frac{1}{f_\delta} + \frac{1}{f_\gamma} \right) \dot{U}_2 + \frac{g_{ym}^2}{a^2} U_2 \left(U_1^2 + \frac{U_3^2}{f_\gamma^2}\right) & = 0,\\
    \ddot{U}_3 + H_1 \left(1 + \frac{1}{f_\delta} - \frac{1}{f_\gamma} \right) \dot{U}_3 + \frac{g_{ym}^2}{a^2} U_3 \left(U_1^2 + \frac{U_2^2}{f_\delta^2}\right) & = 0.
\end{align}
\end{subequations}

For comparison with the isotropic reference solution in Case I, we choose the same initial orthonormal gauge amplitude \(Q_0\) in each direction and set the initial electric field to zero. In terms of the coordinate components, these conditions are
\[
    U_i(t_i)=a_i(t_i)Q_0,\qquad \dot U_i(t_i)=0.
\]
The three initial magnetic components then have the same magnitude \(g_{\rm ym}Q_0^2\). Using the same \(Q_0\) and \(g_{\rm ym}\) in both backgrounds gives the same initial energy density and directional pressures,
\begin{equation}
    \rho_{\rm ym}(t_i)=\frac{3}{2}g_{\rm ym}^2Q_0^4,\qquad
    P_x(t_i)=P_y(t_i)=P_z(t_i)=\frac{\rho_{\rm ym}(t_i)}{3}.
\end{equation}
Thus, \(\Delta P(t_i)=0\) in both cases. The Case I reference
preserves this equality exactly. In Case II, we can follow any
pressure difference that develops from the same initial condensate.

We consider the de Sitter, radiation-era, and matter-era forms
for the first directional scale factor \(a_1(t)=a(t)\). In each run, we obtain the YM energy density and directional pressures from the field solution. As shown at the beginning of Section \ref{sec:YMBianchi}, their
evolution satisfies
\begin{equation}
    \dot\rho_{\rm ym}
    +H_1(\rho_{\rm ym}+P_x)
    +H_2(\rho_{\rm ym}+P_y)
    +H_3(\rho_{\rm ym}+P_z)=0.
\end{equation}
Although the mean pressure remains \(\rho_{\rm ym}/3\), the
dilution of the condensate depends on how each directional
pressure evolves relative to its corresponding expansion rate.
%--------------------------------------------------
\subsubsection{Asymptotically de Sitter phase}
\label{sec:caseII-deSitter}

\begin{figure}[ht]
    \centering
    \includegraphics[width=0.72\linewidth]{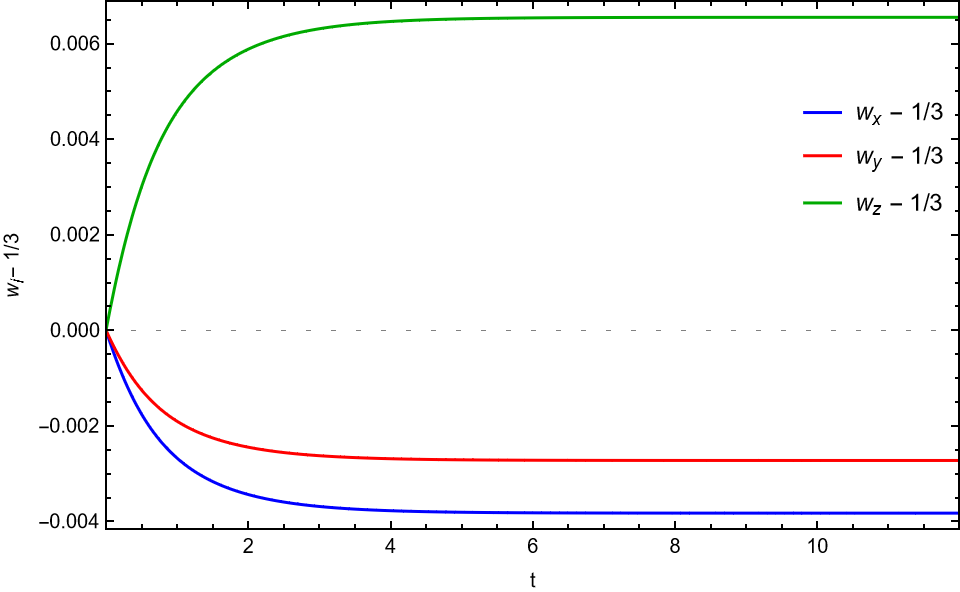}
    \caption{Departure of the directional YM pressure ratios
    \(w_i=P_i/\rho_{\rm ym}\) from \(1/3\) during the de Sitter
    phase of Case~II. The horizontal zero line gives the matched
    shear-free reference solution. The Case~II run uses
    \(\delta=0.001\), \(\gamma=0.0095\), \(H_{\rm ds}=1\),
    and \(g_{\rm ym}=1/2\), with equal initial orthonormal
    amplitudes \(Q_0=1\) and vanishing initial electric field.}
    \label{fig:caseII-deSitter-pressure}
\end{figure}

We first consider exponential expansion along the first direction, \(a_1(t)=a(t)=e^{H_{\rm ds}t}\), with \(H_{\rm ds}=1\) and \(t_i=0\). The remaining scale factors are \(a_2=a+\delta\) and \(a_3=a+\gamma\), with \(\delta=0.001\) and \(\gamma=0.0095\). To start with the same physical condensate as in the shear-free reference solution, we take \(U_i(0)=a_i(0)Q_0\) and \(\dot U_i(0)=0\), with \(Q_0=1\) and \(g_{\rm ym}=1/2\). All three directional pressure ratios therefore start at \(1/3\). To resolve their subsequent separation, we plot \(w_i-1/3\) in
Fig. \ref{fig:caseII-deSitter-pressure}.

The initial separation of the curves can be understood from the directional expansion rates. At \(t=0\) the condensate is purely magnetic. The magnetic component along \(x\), for example, is proportional to \(U_2U_3/(a_2a_3)\). Since the initial field velocities vanish, its initial rate of change is determined by the expansion of the transverse area \(a_2a_3\). Applying the same argument to the other two components gives
\begin{equation}
    \left.\frac{d w_i}{dt}\right|_{t=0}
    =-\frac{4}{3}\bigl[H_i(0)-\bar H(0)\bigr].
\end{equation}
For the chosen offsets, \(H_1(0)>\bar H(0)>H_3(0)\). Accordingly, \(w_x\) initially falls below \(1/3\), while \(w_z\) rises above it. The mean of the three directional ratios remains equal to \(1/3\) throughout the evolution.

As \(a(t)\) grows, the fractional offsets \(\delta/a\) and
\(\gamma/a\) decrease and the directional expansion rates approach one another. The pressure ratios, however, approach slightly different values. At \(t=12\) the numerical solution gives \(\Delta P\simeq0.0208\), starting from \(\Delta P(0)=0\). By the end of the run, the directional expansion rates are nearly equal, yet the condensate retains a small pressure difference relative to its own energy density. The late-time pressure ratios thus retain an imprint of the earlier anisotropic expansion, even as the absolute stress is diluted.

%------------------------------------------------
\subsubsection{Radiation-dominated era}
\label{sec:caseII-radiation}

\begin{figure}[ht]
    \centering
    \includegraphics[width=0.72\linewidth]{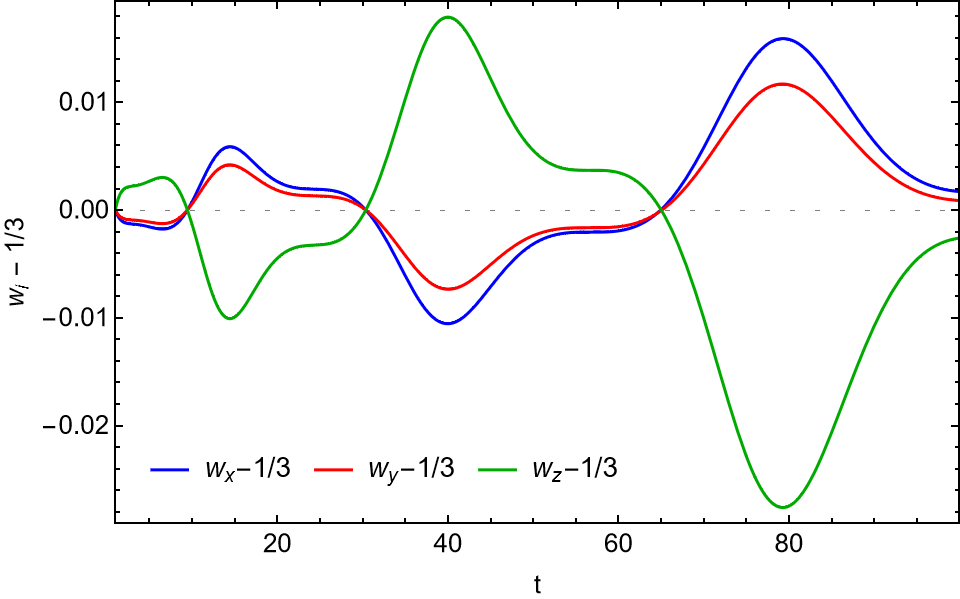}
    \caption{Directional pressure ratios of the YM condensate
    during radiation domination in Case~II. The curves show
    \(w_i-1/3\) over \(1\leq t\leq100\) for
    \(\delta=0.001\) and \(\gamma=0.0095\). The condensate is
    initialized with equal orthonormal amplitudes \(Q_0=1\),
    vanishing electric field, and \(g_{\rm ym}=1/2\).
    The horizontal zero line gives the matched shear-free solution.}
    \label{fig:caseII-radiation-pressure}
\end{figure}

For the radiation-dominated era, we take \(a_1(t)=(t/t_i)^{1/2}\), with \(t_i=1\), and retain \(a_2=a_1+\delta\) and \(a_3=a_1+\gamma\). We use the same offsets and the same initial condensate as in the de Sitter run: \(\delta=0.001\), \(\gamma=0.0095\), \(g_{\rm ym}=1/2\), \(U_i(t_i)=a_i(t_i)Q_0\), and \(\dot U_i(t_i)=0\), with \(Q_0=1\). Thus, the three directional pressures are initially equal. Fig. (\ref{fig:caseII-radiation-pressure}) shows their subsequent evolution relative to the isotropic value \(w_i=1/3\).

The three directional pressure ratios initially coincide and subsequently change their ordering several times. Around \(t=40\), \(w_z\) lies above the isotropic value while \(w_x\) and \(w_y\) lie below it. Around \(t=80\), this ordering is reversed and the pressure separation is largest, with \(\Delta P\simeq0.087\). All three pressures remain positive over the interval shown, and their mean continues to satisfy \(P_{\rm eff}=\rho_{\rm ym}/3\).

To examine whether this pressure splitting appreciably affects
the dilution of the condensate, we use the mean scale factor
\(\bar a=(a_1a_2a_3)^{1/3}\) and evaluate
\begin{equation}
    R(t)=
    \frac{\rho_{\rm ym}(t)\,\bar a(t)^4}
         {\rho_{\rm ym}(t_i)\,\bar a(t_i)^4}.
\end{equation}
For exact radiation-like dilution, \(R=1\). From directional
energy conservation,
\begin{equation}{\label{eq:Req}}
    \frac{d\ln R}{dt}
    =-\sum_{i=1}^{3}(H_i-\bar H)
                     \left(w_i-\frac{1}{3}\right).
\end{equation}

To see why the pressure splitting has such a small effect on the density, consider scaling both offsets as $(\delta,\gamma)\to\epsilon(\delta,\gamma)$ while keeping the initial orthonormal field amplitudes fixed and the initial electric field zero. At $\epsilon=0$, the expansion is shear-free and $w_i=1/3$ throughout. For small offsets, the differences $H_i-\bar H$ are first order in $\epsilon$ and induce first-order departures of $w_i$ from $1/3$. These two departures enter Eq. \ref{eq:Req} through their product. Since $R(t_i)=1$, it follows that $R(t)-1$ is of order $\epsilon^2$ over a fixed time interval. For the offsets used in Fig. \ref{fig:caseII-radiation-pressure}, the largest difference between two directional pressures reaches $4.4\%$ of $\rho_{\rm YM}$, while the largest sampled value of $|R-1|$ is only $1.1\times10^{-5}$ over $1\leq t\leq100$.

%-------------------------------------------------
\subsubsection{Matter-dominated era}
\label{sec:caseII-matter}

For the matter-dominated era, we take \(a_1(t)=(t/t_i)^{2/3}\), with \(t_i=1\), \(a_2=a_1+\delta\), and \(a_3=a_1+\gamma\). We retain the offsets \(\delta=0.001\) and \(\gamma=0.0095\) and the same initially isotropic condensate as in the radiation run, with \(Q_0=1\), \(g_{\rm ym}=1/2\), and \(\dot U_i(t_i)=0\). The initial energy density and pressures are therefore the same in both runs.

The directional pressures separate as the field evolves. Over
\(1\leq t\leq100\), the largest sampled normalized pressure
difference is \(\Delta P\simeq0.070\), reached near \(t=94\).
Although the individual pressures differ, their mean satisfies
\(P_{\rm eff}=\rho_{\rm ym}/3\) throughout. Using the density
ratio \(R(t)\) defined in Section\ref{sec:caseII-radiation},
we find a maximum sampled deviation \(\lvert R-1\rvert
\simeq1.65\times10^{-5}\) over the same interval.

The consequence for the YM contribution is different from that
in the radiation background. For separately conserved pressureless matter, \(\rho_{\rm mat}\propto\bar a^{-3}\), where \(\bar a=(a_1a_2a_3)^{1/3}\). Hence,
\begin{equation}
    \frac{\rho_{\rm ym}(t)}{\rho_{\rm mat}(t)}
    =
    \frac{\rho_{\rm ym}(t_i)}{\rho_{\rm mat}(t_i)}
    \frac{\bar a(t_i)}{\bar a(t)}\,R(t).
\end{equation}
For the parameters considered here, \(R(t)\) stays close to unity. The YM fraction therefore falls approximately as \(\bar a^{-1}\) even while its directional pressures remain distinct.

%---------------------------------------------------
\subsection{Cosmological implications of the YM anisotropic stress}
\label{sec:YM-anisotropic-stress}

In both Bianchi I cases, the mean YM pressure satisfies
\(P_{\rm eff}=\rho_{\rm ym}/3\), even when the individual pressures differ. To identify the part of the stress that distinguishes the three directions, we write its traceless spatial part in the orthonormal frame of a comoving observer as
\begin{equation}
    \pi_{\hat i\hat j}
    = T_{\hat i\hat j}-P_{\rm eff}\delta_{ij}
    = \rho_{\rm ym}\,
      \mathrm{diag}\!\left(
        w_x-\frac13,\,
        w_y-\frac13,\,
        w_z-\frac13
      \right).
\end{equation}
Thus the quantities \(w_i-1/3\) plotted in Case II are the directional anisotropic stresses in units of the YM energy density. In Case I, an initially isotropic condensate remains isotropic, whereas unequal initial field strengths can give a nonzero stress even on the shear-free background. In Case II, the stress develops from zero when the same initially isotropic condensate evolves with unequal directional expansion rates.

To assess the magnitude of this stress on cosmological scales,
we must also specify the abundance of the condensate. Writing
\(f_{\rm ym}=\rho_{\rm ym}/\rho_{\rm tot}\), we have
\begin{equation}
    \frac{\pi_{\hat i\hat i}}{\rho_{\rm tot}}
    = f_{\rm ym}\left(w_i-\frac13\right)
    \qquad \text{(no sum over \(i\))}.
\end{equation}
For example, in the Case II radiation run, the largest sampled value of \(\Delta P\) is approximately \(0.087\). Since \(\Delta P=2(P_{\max}-P_{\min})/\rho_{\rm YM}\), the largest directional pressure separation is about \(4.4\%\) of the YM energy density. Its fraction of the total energy density at that time is therefore \(0.044\,f_{\rm ym}\). This value is the maximum instantaneous pressure separation over the interval shown. For bounded field evolution rapid compared with the expansion, the time-averaged stress can be isotropic \cite{Bianchiscale} . Section \ref{sec:Observations} constrains the abundance of a decoupled YM component for an FLRW expansion history. Our radiation-era calculation shows that the condensate continues to dilute very nearly as \(\bar a^{-4}\) for the offsets considered here. A quantitative BBN constraint in Case II would additionally require the expansion history during nucleosynthesis.

The gravitational role of the homogeneous stress can be seen from the difference of two directional Einstein equations. For the Bianchi I metric, \(R^i{}_i=\dot H_i+3\bar H H_i\) (no sum over \(i\), here $R^\mu{}_\nu$ is Ricci Tensor). Subtracting the \(j\)-direction spatial Einstein equation from the \(i\)-direction equation therefore gives
\begin{equation}
    \frac{d}{dt}(H_i-H_j)+3\bar H(H_i-H_j)
    =8\pi G\bigl(P_i^{\rm tot}-P_j^{\rm tot}\bigr),
    \qquad i\ne j .
\end{equation}
The YM contribution to the source is the pressure difference \(P_i-P_j\) computed above. In the present analysis, we prescribe the scale factors and calculate the response of the condensate. Evolving the coupled Einstein--YM equations would determine the resulting change in the background shear. Extending this calculation to gravitational-wave or CMB polarization spectra would further require the evolution of spatially dependent metric and matter perturbations.

%----------------------------------------------
\subsection{Summary}

We studied the evolution of a homogeneous \(SU(2)\) YM condensate for two choices of the Bianchi~I scale factors. In both cases the mean pressure satisfies \(P_{\rm eff}=\rho_{\rm ym}/3\) throughout the evolution. The individual pressures, however, depend on both the initial field configuration and the directional expansion rates.

In Case I, the scale factors are proportional to a common \(a(t)\), so the expansion is shear-free. An initially isotropic condensate remains isotropic in this background. For unequal initial field strengths, the directional pressures can remain distinct even as the energy density decreases exactly as \(a^{-4}\). In the de Sitter example, the directional pressure ratios approach different limiting values. In the radiation and matter eras, the matched initial data give the same field evolution as a function of elapsed conformal time, with the expansion law determining when each feature occurs in cosmic time.

In Case II, the directional expansion rates differ. We initialized the condensate with equal field strengths in an orthonormal frame and vanishing initial electric field, so that all three pressures were equal at the initial time. A pressure difference subsequently developed. In the de Sitter run, a finite relative pressure difference persisted after the expansion rates had become nearly equal. In the radiation run, the pressures changed their ordering several times. Over \(1\leq t\leq100\), the largest sampled value of \(\Delta P\) was approximately \(0.087\), while \(\rho_{\rm ym}\bar a^4\) varied from its initial value by only about \(1.1\times10^{-5}\) in fractional terms, where \(\bar a=(a_1a_2a_3)^{1/3}\). For this condensate, the directional pressures therefore provide a more sensitive measure of the response to anisotropic expansion than the total energy density.

%-----------------------------------------------------
\section{Conclusion}
\label{sec:conclusion}

We studied how cosmological expansion affects the energy density and directional pressures of a homogeneous \(SU(2)\) Yang--Mills condensate. We first considered an isotropic field configuration in a spatially flat FLRW spacetime. In conformal time, the field equation has the same form in the de Sitter, radiation-dominated, and matter-dominated eras, and its solution can be written in terms of a Jacobi elliptic function. The expansion history determines how this solution evolves in cosmic time. In all three eras, the condensate satisfies \(P_{\rm ym}=\rho_{\rm ym}/3\) and \(\rho_{\rm ym}\propto a^{-4}\) exactly.

For a decoupled YM component that remains radiation-like through nucleosynthesis, this scaling allows us to relate the condensate initial data to the BBN limit on extra radiation. Assigning the allowed excess radiation density to the YM field gives \(\rho_{\rm ym}<2.34\times10^3\,\mathrm{MeV}^4\) at the reference temperature \(T=10\,\mathrm{MeV}\). The corresponding bound at another initial time follows from the conservation of \(a^4\rho_{\rm ym}\). This constrains the energy carried by the condensate. To determine how that energy is distributed among the directional stresses, we examined the three field components independently in Bianchi I spacetime.

The two backgrounds considered here distinguish a pressure
difference already present in the initial condensate from one
generated by the expansion. In Case I, the directional scale
factors are proportional and the expansion is shear-free. An
initially isotropic condensate remains isotropic, while unequal initial field strengths can sustain unequal pressures even though the total energy density still scales exactly as \(a^{-4}\). In Case II, the directional expansion rates differ. Starting with the same physical field strengths and equal pressures as in the isotropic reference solution, we find that the pressures separate during the evolution. In the de Sitter example, a relative pressure difference persists after the directional expansion rates have become nearly equal.

The radiation-era calculation illustrates why the directional pressures are informative. For the offsets and initial data used in Case~II, the largest sampled difference between two pressures was about \(4.4\%\) of the YM energy density. Over the same interval, the fractional change in \(\rho_{\rm ym}\bar a^4\) was only about \(1.1\times10^{-5}\), where \(\bar a=(a_1a_2a_3)^{1/3}\).  For an initially isotropic condensate, weak directional expansion therefore splits the pressure ratios at first order in the offsets, whereas its correction to radiation-like dilution enters at second order. Thus, a density evolution very close to that of radiation can coexist with a resolved anisotropic stress. Its contribution to the total cosmological stress depends also on the abundance of the YM condensate.

Throughout this work, we prescribed the expansion and followed the response of the field. A natural next step is to evolve the directional scale factors together with the condensate in the
coupled Einstein--Yang--Mills system. This would determine how
the pressure differences found here feed back on the expansion
and whether that feedback changes their subsequent evolution.

%--------------------------------------------------
\vspace{0.5cm}

\section*{Acknowledgements}

I thank Professor Arundhati Dasgupta, for carefully reading the manuscript and for her comments and corrections.

%--------------------------------------------------

\appendix
\section{First-order solutions during radiation and matter domination}{\label{app:self}}
Here, we discuss the procedure to obtain the perturbative solutions to the YM equations in radiation and matter-dominated eras described in Sec: \ref{sec:radFLRW} and \ref{sec:matFLRW}. More specifically, to find the solutions to the equations Eqs. (\ref{eq:YMradFLRW}) and (\ref{eq:YMmatFLRW}):
\begin{equation}
    \ddot{U}(t) + \frac{1}{2t} \dot{U}(t) + \frac{2g_{ym}^2}{a_0^2 t}U^3(t) = 0, \qquad
    \ddot{U}(t) + \frac{2}{3t} \dot{U}(t) + \frac{2g_{ym}^2}{a_0^2 t^{4/3}}U^3(t) = 0.
\end{equation}

Let us write a general equation as follows
\begin{equation}{\label{eqapp:Ugen}}
    \ddot{U}(t) + \frac{c}{t} \dot{U}(t) + \frac{k}{t^n}U^3(t) = 0,
\end{equation}
where $k=2g^2_{ym}/a_0^2$, $c=1/2$ and $2/3$ for radiation-dominated and matter-dominated cases, respectively, and $n=1$ and $4/3$ for radiation-dominated and matter-dominated cases, respectively.

We use a technique called the self-similar method to find the solutions for this equation. According to this method, we assume the solution to be of the form 
\begin{equation}
    U(t) = t^\alpha\ V (\xi), {\rm where}\;  \xi = \ln t.
\end{equation}
Then, by evaluating the derivatives and substituting in the Eq. (\ref{eqapp:Ugen}), we get
\begin{equation}
    \left[\alpha(\alpha-1) + c \alpha  \right]\ V \ t^{\alpha-2} + (2 \alpha -1 +c)\ t^{\alpha-2}\ \dot{V} + t^{\alpha-2}\ \ddot{V} + k\ t^{3\alpha-n}\ V^3 = 0,
\end{equation}
where $\dot{V}= dV/d\xi$ and $\ddot{V}=d^2V/d\xi^2$. Since the equation has to be self-consistent, the powers of $t$ have to same. The first three terms have the same power. Thus, by matching the powers of $t$ of the first and the last term, we get the expression for $\alpha$ as
\begin{equation}
    \alpha-2  = 3\alpha-n \implies \alpha  = \frac{n-2}{2}.
\end{equation}
Then, the equation becomes
\begin{equation}
     t^{\alpha-2} \Big(\left[\alpha(\alpha-1) + c \alpha  \right]\ V \ + (2 \alpha -1 + c)\  \dot{V} +  \ddot{V} + k\  V^3 \Big) = 0. 
\end{equation}
which leads to 
\begin{equation}{\label{eqapp:phigen}}
    \ddot{V}+ p\ \dot{V} + q\ V + k\ V^3 = 0,
\end{equation}
where $q = \alpha(\alpha-1) + c \alpha $ and $p = 2 \alpha -1 + c $. The above equation is a type of Duffing equation, which is a well-known non-linear oscillator problem. The general form of the Duffing equation is as follows:
\begin{equation}
    y''(t) + A y'(t) + B y(t) + C y^3(t) = F(t), 
\end{equation}
where $A$ is the damping coefficient, $B$ is the linear stiffness coefficient, $C$ is the non-linear stiffness coefficient and $F(t)$ is the external forcing term. In general, it is very hard to solve because of the non-linear term $y^3$. One can find the approximate solutions for small $C$ using the perturbation method.

Coming back to our Eq. (\ref{eqapp:phigen}), assuming $|k|\ll 1$, write the solution as 
\begin{equation}
    V = V_0 + k\ V_1 + k^2\ V_2 + ... =  \sum_{m=0}^\infty k^m\ V_m
\end{equation}
where $V_m$ is the $m^{th}$-order solution. Now, substituting the above solution in Eq. (\ref{eqapp:phigen}), we get
\begin{equation}
    \left[ \ddot{V}_0 + p\ \dot{V}_0 + q\ V_0  \right] + k \left[ \ddot{V}_1 + p\ \dot{V}_1 + q\ V_1 + V_0^3 \right] + k^2 \left[ \ddot{V}_2 + p\ \dot{V}_2 + q\ V_2 + 3 V_0^2 V_1  \right] + ... = 0.
\end{equation}

Consider the zero-order equation ($k=0$),
\begin{equation}
    \ddot{V}_0 + p\ \dot{V}_0 + q\ V_0  = 0.
\end{equation}
This is a homogeneous linear second-order differential equation with constant coefficients which is easy to solve. Let $V_0 (\xi) = e^{\lambda \xi}$, then the equation becomes 
\begin{equation}
    \lambda^2 + p\ \lambda + q = 0,
\end{equation}
which is solved to obtain $\lambda = (-p\ \pm\ \sqrt{p^2-4q})/2 $. Let the two roots be $\lambda_1$ and $\lambda_2$. The general solution is to be written as 
\begin{equation}
    V_0(\xi) = c_1\ e^{\lambda_1\ \xi} + c_2\ e^{\lambda_2\ \xi}.
\end{equation}

Now, consider the first-order equation ($\mathcal{O}(k)$),
\begin{equation}{\label{eqapp:phifirsteq}}
    \ddot{V}_1 + p\ \dot{V}_1 + q\ V_1 + V_0^3 = 0.
\end{equation}
This is a non-homogeneous linear second-order differential equation with constant coefficients. One can solve this using a method of undetermined coefficients or variation of parameters. The general solution for the above equation will be a combination of homogeneous and particular solutions as 
\begin{equation}
    V_1 (\xi) = V_{1h}(\xi) + V_{1p} (\xi),
\end{equation}
where $V_{1h}$ is the homogeneous solution given by $V_{1h}(\xi) = c_3\ e^{\lambda_1\ \xi} + c_4\ e^{\lambda_2\ \xi}$ and the $V_{1p}$ is the particular solution. Using the method of undetermined coefficients, we write the particular solution as 
\begin{equation}
    V_{1p}(\xi) = K_1\ e^{3\lambda_1\ \xi} + K_2\ e^{3\lambda_2\ \xi} + K_3\ e^{(2\lambda_1+\lambda_2) \xi} + K_4\ e^{(\lambda_1 + 2 \lambda_2) \xi}, 
\end{equation}
where $K_1, K_2, K_3$ and $K_4$ are the constant to be determined. Now, plug the above particular solution in Eq. (\ref{eqapp:phifirsteq}) and solve for the above constants. The constants obtained are 
\begin{align}
    K_1 & = \frac{-c_1^3}{9\lambda_1^2 + 3 \lambda_1 p+ q},\\
    K_2 & = \frac{-c_2^3}{9\lambda_2^2 + 3 \lambda_2 p+ q},\\
    K_3 & = \frac{-3 c_1^2 c_2}{(2\lambda_1+ \lambda_2)^2 + p (2\lambda_1 + \lambda_2) + q},\\
    K_4 & = \frac{-3 c_1 c_2^2}{(\lambda_1 + 2 \lambda_2)^2 + p (\lambda_1 + 2 \lambda_2)+q}.
\end{align}
Then, the solution up to the first order is given by 
\begin{align}
    V(\xi) & = V_0 (\xi) + k\ V_1 (\xi),\\
              & = c_1\ e^{\lambda_1\ \xi} + c_2\ e^{\lambda_2\ \xi} + k \left[ c_3\ e^{\lambda_1\ \xi} + c_4\ e^{\lambda_2\ \xi} + K_1\ e^{3\lambda_1\ \xi} + K_2\ e^{3\lambda_2\ \xi} + K_3\ e^{(2\lambda_1+\lambda_2) \xi} + K_4\ e^{(\lambda_1 + 2 \lambda_2) \xi} \right]
\end{align}
Similarly, one can find the later terms by solving higher-order equations in $k$. Let's keep up to first-order terms only. Now, substitute the $\xi=\ln t$ in the above expression and multiply with $t^\alpha$ to get $U(t)$ as
\begin{multline}
    U(t) \approx c_1\ t^{\alpha + \lambda_1} + c_2\ t^{\alpha+\lambda_2} + k \left[c_3\ t^{\alpha + \lambda_1} + c_4\ t^{\alpha+\lambda_2} + K_1\ t^{\alpha+3\lambda_1} + K_2\ t^{\alpha+ 3\lambda_2} \right. \\ \left. + K_3\ t^{\alpha+2\lambda_1 + \lambda_2}  + K_4\ t^{\alpha+\lambda_1 + 2 \lambda_2} \right].
\end{multline}
In case of radiation-dominated case, we have $n=1,\ c=1/2$, then $q=1/2$ and $p=-3/2$ which leads to 
\begin{equation}
    \lambda_1 = 1, {\rm and}\; \lambda_2 = \frac12.
\end{equation}
Then, the solution becomes
\begin{equation}
    U(t) = c_1\ t^{1/2} + c_2 +  \frac{2g^2_{ym}}{a_0^2} \left[ c_3\ t^{1/2} + c_4 + K_1\ t^{5/2}+K_2\ t +K_3\ t^2 + K_4 t^{3/2} \right].
\end{equation}

Similarly, in the case of the matter-dominated era, we have $n=4/3,\ c=2/3$, then $q=2/9$ and $p=-1$, which gives 
\begin{equation}
    \lambda_1 = \frac23, {\rm and}\; \lambda_2 =\frac13.
\end{equation}
Then, the solution in a matter-dominated era becomes as 
\begin{equation}
    U(t) = c_1\ t^{1/3} + c_2 +  \frac{2g^2_{ym}}{a_0^2} \left[ c_3\ t^{1/3} + c_4 + K_1\ t^{5/3} +K_2\ t^{2/3}+K_3\ t^{4/3} + K_4\ t \right].
\end{equation}

\printbibliography

\end{document}